\documentclass[aps,prl,reprint,longbibliography,floatfix,nofootinbib]{revtex4-2}
\usepackage{amsmath,amssymb,amsthm,booktabs,enumitem}
\usepackage{microtype,xcolor}
\definecolor{linkblue}{RGB}{0,66,175}
\usepackage[unicode=true,colorlinks=true,allcolors=linkblue,bookmarksnumbered=true]{hyperref}
\hypersetup{pdftitle={Characterizing Entanglement Reversibility in Arbitrary Finite Dimensions},pdfauthor={Dong-Dong Dong, Xue-Ke Song, Liu Ye, and Dong Wang}}
\newif\ifmarkrevisions
\markrevisionsfalse
\newcommand{\revisioncolor}{\ifmarkrevisions\color{red}\fi}
\DeclareRobustCommand{\revised}[1]{{\revisioncolor #1}}
\newif\ifmarkproofedits
\markproofeditsfalse
\newcommand{\proofedit}[1]{{\ifmarkproofedits\color{red}\fi#1}}
\newif\ifmarkgeneric
\markgenericfalse
\DeclareRobustCommand{\genericedit}[1]{{\ifmarkgeneric\color{red}\fi#1}}
\theoremstyle{definition}
\newtheorem{theorem}{Theorem}
\newtheorem{lemma}{Lemma}
\newtheorem{corollary}{Corollary}
\newtheorem{prop}{Proposition}
\newcommand{\EF}{E_{\mathrm F}}
\newcommand{\EC}{E_{\mathrm C}}
\newcommand{\ED}{E_{\mathrm D}}
\newcommand{\EP}{E_{\mathrm D}^{\mathrm{PPT}}}
\newcommand{\Tr}{\operatorname{Tr}}
\newcommand{\supp}{\operatorname{supp}}
\newcommand{\rk}{\operatorname{rank}}
\newcommand{\ket}[1]{|#1\rangle}
\newcommand{\bra}[1]{\langle #1|}
\newcommand{\ov}[2]{\langle #1|#2\rangle}
\newcommand{\pr}[1]{|#1\rangle\!\langle #1|}
\newcommand{\dy}[2]{|#1\rangle\!\langle #2|}
\newcommand{\hc}{\mathrm{H.c.}}
\newcommand{\id}{\mathbb I}
\newcommand{\de}{D_{\mathrm e}}
\newcommand{\dd}{\mathrm{d}}
\newcommand{\ft}{F_{\mathrm{dist}}}
\newcommand{\fp}{F_{\mathrm{prep}}}
\newcommand{\para}[1]{\par\emph{#1.}---}
\newcommand{\arX}[1]{\href{https://arxiv.org/abs/#1}{arXiv:#1}}
\newcommand{\DOI}[2]{\href{https://doi.org/#1}{#2}}
\newcommand{\ran}{\operatorname{ran}}
\newcommand{\diag}{\operatorname{diag}}

\newcommand{\eav}{\overline E}
\newcommand{\sr}{\operatorname{SR}}
\newcommand{\sep}{\sigma_{\mathrm{sep}}}
\newcommand{\sps}{\operatorname{span}}
\newcommand{\Esq}{E_{\mathrm{sq}}}
\newcommand{\papertitle}{Characterizing Entanglement Reversibility in Arbitrary Finite Dimensions}
\newcommand{\topic}[1]{\emph{#1}---}

\begin{document}
\title{\papertitle}
\author{Dong-Dong Dong}
\author{Xue-Ke Song}
\author{Liu Ye}
\author{Dong Wang}
\email{dwang@ahu.edu.cn}
\affiliation{State Key Laboratory of Opto-Electronic Information Acquisition and Protection Technology,\\
School of Materials Science and Engineering, and School of Physics, Anhui University, Hefei 230601, China}
\date{\today}
\makeatletter
\renewcommand{\frontmatter@abstractwidth}{0.95\textwidth}
\makeatother
\begin{abstract}
\genericedit{We prove that in arbitrary finite dimensions, reversibility forces entanglement cost to equal single-copy entanglement of formation.} We classify reversible $2\times d$ and $3\times d$ states and those of rank $\le2$ or nullity $\le9$. Single-copy local operations and classical communication (LOCC) followed by concentration \genericedit{recover} the full rate. For a reversible $11\times34$ state, fixed-block LOCC \genericedit{preprocessing} and hashing fall short even with a finite-dimensional pure catalyst. \genericedit{At each rank $m\ge2$, entangled states are exponentially irreversible outside a set of measure zero. In the classified families, ordinary and exponential irreversibility are equivalent.}
\end{abstract}
\maketitle
\pdfbookmark[0]{Letter}{letter}

\topic{Introduction.}
Which mixed quantum states can two distant laboratories prepare from Bell pairs and convert back at the same asymptotic rate? For pure states the conversion is reversible, with the entropy of either subsystem fixing the rate in both directions~\cite{BBPS}. Bound entangled states cost entanglement but yield none~\cite{bound}. Even a mixture of two Bell states can incur a loss~\cite{VDC}. What feature of a density matrix distinguishes a reversible mixture from an irreversible one?

Consider a source that sends a Bell pair with probability $p$. Otherwise Alice receives a maximally mixed qubit and Bob an orthogonal erasure flag. Bob can read the flag without disturbing an intact pair. This recovers the $p$ Bell pairs per copy needed for preparation. Replacing the flag by a maximally mixed qubit and forgetting the erasure can leave the state entangled but irreversible.

In 1998, Horodecki \emph{et al.} proved that a locally orthogonal pure-state decomposition, as in this example, suffices for reversibility and conjectured that it is necessary~\cite{HHH}. In 2005, Livine and Terno found counterexamples among states of zero total angular momentum~\cite{LT}. They proposed a weaker requirement. For some pure-state decomposition, the parties must be able to identify each component by local operations and classical communication (LOCC) without disturbing it. In 2015, Chitambar \emph{et al.} asked whether reversible states exist beyond the LOCC-flagged class~\cite{CFH}. For an LOCC-flagged state, a protocol on one copy produces a known pure state on each branch and preserves the input on average. Sorting the outputs by branch and concentrating each pure state separately then yields the full rate.

Vollbrecht \emph{et al.} \revised{proved generic irreversibility within a symmetric family~\cite{VWW}. For high-dimensional random states, Hayden \emph{et al.} found a large gap between entanglement of formation and distillable entanglement~\cite{HLW}.} Wu gave a sufficient condition based on correlations~\cite{Wu}. Wang and Duan proved that certain antisymmetric states remain irreversible even under operations preserving positivity of the partial transpose~\cite{WDanti}. Song and Zong studied exact LOCC conversions between mixed states~\cite{SZ}. \genericedit{How does equality of distillable entanglement $\ED$ and entanglement cost $\EC$ constrain the state and its optimal protocols? If $\ED<\EC$, do both optimal conversion fidelities decay exponentially on a common open interval of rates~\cite{Kondra}?}

In this Letter we show that the entanglement cost of every reversible state equals its single-copy entanglement of formation $\EF$. \revised{Thus $\ED<\EF$ already implies $\ED<\EC$.} We classify reversible $2\times d$ and $3\times d$ states and those of rank at most two or nullity at most nine. For each such state, single-copy LOCC yields known pure states of mean entanglement $\EC$. Two qutrits are the smallest system in which attaining this rate can require two-way communication. Beyond these families, we construct a reversible $11\times34$ state outside the LOCC-flagged class. Here no fixed block suffices for optimal distillation by LOCC preprocessing and hashing, even with a fixed finite-dimensional pure catalyst. \genericedit{Finally, at every fixed rank above one, we show that entangled states are exponentially irreversible outside a set of measure zero. In the families we classify, ordinary and exponential irreversibility are equivalent.}

\topic{A criterion for entanglement reversibility.}
We consider independent copies of a finite-dimensional state $\rho_{AB}$, two-way LOCC, and vanishing error. The entanglement cost $\EC$ is the infimum consumption of Bell pairs per copy in preparation. The distillable entanglement $\ED$ is the supremum yield in the reverse direction. Neither rate allows borrowed entanglement. The state is reversible if $\ED=\EC$.

We measure entropy in bits. The entanglement of formation (EOF)~\cite{BDSW} is
\begin{equation}\label{ef}
 \EF(\rho)=\min\sum_i p_i S\bigl(\Tr_B\pr{\psi_i}\bigr),
\end{equation}
where the minimum runs over all finite ensembles of normalized pure states satisfying $\rho=\sum_i p_i\pr{\psi_i}$. Allowing the ensemble vectors to span $k$ copies gives the cost after regularization~\cite{HHT}. Squashed entanglement $\Esq$, half the infimum of the conditional mutual information $I(A:B|Z)$ over extensions of $\rho_{AB}$, lies between the two rates~\cite{CW},
\begin{equation}\label{operational}
 \ED\le\Esq\le\EC=\lim_{k\to\infty}
 \frac{\EF(\rho^{\otimes k})}{k}\le\EF .
\end{equation}

Thus even a proof that $\ED<\EF$ appears to leave open the possibility that joint preparation lowers the cost to the distillation rate. Our first result excludes this possibility.

\begin{theorem}[Reversibility in all finite dimensions]\label{bridge}
For every finite-dimensional bipartite state,
\begin{equation}\label{bridgeeq}
 \ED=\EC\quad\Longleftrightarrow\quad\ED=\EF .
\end{equation}
In fact, $\Esq=\EC$ implies $\EF=\EC$. Every reversible state satisfies $\EF(\rho^{\otimes k})=k\EF(\rho)$ for all $k\ge1$.
\end{theorem}

\begin{proof}[Proof sketch]
If $\EC=\Esq$, the excess
\[
 g_n=\frac{\EF(\rho^{\otimes n})}{n}-\Esq(\rho)
\]
tends to zero. Sample from an optimal ensemble for $n$ copies. Order the pairs randomly and select one pair $AB$ uniformly. Let $R_0$ denote Alice's preceding systems and $T$ Bob's remaining systems. Purity and the chain rule give
\begin{equation}\label{orderletter}
 \tfrac12\,\mathbb E I(A:BT|R_0)=\Esq(\rho)+g_n .
\end{equation}
Each predecessor count contributes a nonnegative excess in Eq.~\eqref{orderletter}, since discarding $T$ and conditioning also on the ensemble and ordering labels gives an extension of $\rho$.

Measuring $R_0$ can increase conditional mutual information. We repeatedly split the predecessors at random and retain a random group. At a random depth, local measurements capture the groups' mean information about $AB$ with arbitrarily small error~\cite{QR}. Sampling independently on both sides yields pure branches $\gamma$ on $ABR'T'$ satisfying~\cite[Sec.~\ref{general}]{SM}
\begin{align}
 &\tfrac12\mathbb E I(A:B)_\gamma-\Esq(\rho)
   +\tfrac14\mathbb E(u+v)\le c g_n+a ,\label{twolossletter}\\
 &u=I(A:T'|B)_\gamma,\qquad v=I(B:R'|A)_\gamma.\notag
\end{align}
At fixed accuracy $a$, reweighting costs a factor $c$ independent of $n$. Since $\mathbb E\gamma_{AB}=\rho$, convexity of $\Esq$ and the trivial extension make the first difference nonnegative. Both terms in Eq.~\eqref{twolossletter} vanish by taking $n\to\infty$ then $a\to0$.

Small $u,v$ allow recovery of $T',R'$ from $B,A$, respectively~\cite{FR}, via bounded local environments~\cite{Stine}. At zero error both recoveries preserve $AB$, giving local sectors~\cite{HJPW}. Within each sector, the conditional entropies given $R'$ and $T'$ cancel by purity. Data processing then forces the shared factor to be pure, giving $\EF(\gamma_{AB})\le I(A:B)_\gamma/2$. Compactness makes the error uniform in the residual dimensions. Averaging and convexity give $\EF(\rho)\le\Esq(\rho)$, hence equality by Eq.~\eqref{operational}. For fixed marginals, we also bound the gap between their minimum joint cost~\cite{Schmitt,MRS} and the sum of their squashed entanglements.
\end{proof}

If a joint decomposition of several copies reduced the mean entanglement per copy below $\EF$, repeating it would give $\EC<\EF$ and rule out reversibility. Equality $\EC=\EF$ alone does not guarantee reversibility. Dong et al.~\cite{Dong} showed that $\EC=\EF$ for every two-qubit state and that $\ED<\EC$ for every entangled mixed two-qubit state. The cost equality was independently established by Lin~\cite{Lin} and extends to all qubit--qudit states~\cite{Goel,AF,Vuong}. Even when neither rate is known exactly, Eq.~\eqref{bridgeeq} lets us detect such a loss. It suffices to find an upper bound on $\ED$ strictly below $\EF$.

\topic{Structure of reversible states.}
We apply this observation to the Rains bound~\cite{Rains,WD,EW} on $k\ge1$ copies,
\begin{equation}\label{rletter}
 R_k=\min_{X\ge0,\ \|X^\Gamma\|_1\le1}
                 D(\rho^{\otimes k}\Vert X),
\end{equation}
where $\Gamma$ partially transposes Bob's systems and $D$ is quantum relative entropy in bits. Since $\ED\le R_k/k\le\EF$, reversibility forces $R_k=k\EF$ for every $k$. These equalities constrain how many independent entangled vectors can occur in an optimal ensemble.

Let $\kappa=\dim\ker\rho$ count the zero eigenvalues of $\rho$ with multiplicity. In a finite EOF-optimal ensemble with positive weights, let $m_r$ be the dimension of the span of its vectors of Schmidt rank $r$.

\begin{prop}[Kernel dimension bound]\label{kernelprop}
In arbitrary finite dimensions, every such ensemble of a reversible state satisfies
\begin{equation}\label{kernelletter}
 \kappa\ge\sum_{r\ge2}(r^2-1)m_r .
\end{equation}
Each coefficient is sharp. The bound holds whenever $R_k=k\EF$ for all $k\ge1$.
\end{prop}

The proof is given in Sec.~\ref{kernelbound} of the Supplemental Material.

Let $s$ be the Schmidt number of $\rho$, the smallest integer such that $\rho$ is a mixture of pure states of Schmidt rank at most $s$~\cite{SNdef}. Since $m_r>0$ for some $r\ge s$, Eq.~\eqref{kernelletter} implies that every reversible state satisfies
\begin{equation}\label{rankschmidt}
 \rk\rho+s^2\le d_A d_B+1 .
\end{equation}
Every mixed $d\times d$ state with maximal Schmidt number $s=d$ violates Eq.~\eqref{rankschmidt} and hence satisfies $\ED<\EC$. Every reversible entangled state has $s\ge2$ and hence at least three zero eigenvalues. A uniform mixture of a Bell state and all product basis states outside its $2\times2$ block attains this minimum.

Any nonzero admixture of white noise makes the state full rank. For a reversible entangled input, sufficiently weak noise preserves entanglement because the separable set is closed. Yet distillation now yields fewer Bell pairs per copy than preparation requires.

\genericedit{Which entangled states with a nontrivial kernel allow distillation to recover the full preparation cost?} Write $P_i,Q_i$ for the support projections of the two reductions of $\psi_i$, and $\sep$ for a possibly subnormalized separable operator, including zero.

\goodbreak
\begin{theorem}[Structural classification]\label{classification}
Both parts hold up to local isometries.

\begin{enumerate}[label=\textbf{(\alph*)},ref=\alph*,leftmargin=1.85em,labelsep=0.35em,topsep=2pt,itemsep=2pt,parsep=0pt,beginpenalty=10000]
\item \textbf{Basic classification.}\label{structbasic} If either side is a qubit or qutrit, or if $\kappa\le8$, then $\rho$ is reversible if and only if it has the local support form
\begin{equation}\label{sectorform}
 \rho=\sum_{i=1}^m p_i\pr{\psi_i}+\sep,\quad
 (P_i\otimes Q_i)\sep=0 .
\end{equation}
Here $p_i>0$ and the $\psi_i$ are normalized entangled vectors. Their supports are mutually orthogonal on a common side, or $m\le3$ and each pair has orthogonal supports on at least one side. The sum may be empty.

\item \textbf{Extended classification.}\label{structextended} If $\rk\rho\le2$ or $\kappa=9$, then $\rho$ is reversible if and only if it has the local support form in (a) or a common entangled factor
\begin{equation}\label{factorform}
 \rho=p\pr{\eta}\otimes\tau+\sep ,
\end{equation}
where $\eta$ is an entangled pure state and $\tau$ is a separable state of local labels.

The additional cases are $p=1$ for $\rk\rho\le2$ and $0<p<1$ for $\kappa=9$. In the latter case each side has a four-dimensional subspace carrying a system qubit and a label qubit. For a product label $t$, $\supp\tau=t^\perp$ and the compression of $\sep$ to these subspaces is supported on label $t$.
\end{enumerate}

\noindent The smallest kernel dimension at which a reversible state can require the common entangled factor is $\kappa=9$.

In both parts, reversibility is equivalent to $R_k=k\EF$ for the values of $k$ specified in Table~\ref{overview}. Single-copy \mbox{LOCC} yields a known pure state with mean entangle\-ment $\ED=\EC=\EF$, equal to $\sum_i p_i\EF(\pr{\psi_i})$ in Eq.~\eqref{sectorform} and $p\EF(\pr{\eta})$ in Eq.~\eqref{factorform}.
\end{theorem}

\begin{table}[!ht]
\caption{\label{overview}Rains equality criteria for entanglement reversibility. \revised{The copy numbers in the first three rows are optimal uniformly over each family.}}
\begin{ruledtabular}
\begin{tabular}{lc}
State family & Copies tested\\
\hline
$2\times d$ & $2$\\
$3\times d$ & \revised{$3$}\\
$\operatorname{rank}\rho\le 2$ & $4$\\
$\kappa\le 5$ & \revised{$3$}\\
$6\le\kappa\le9$ & All $k\ge1$\\
\end{tabular}
\end{ruledtabular}
\end{table}

\begin{proof}[Proof sketch]
In Eq.~\eqref{sectorform}, local support tests isolate each signal and reject the noise. With three signals, one party can first isolate the signal shared by two pairs orthogonal on that side. In Eq.~\eqref{factorform}, discard the labels, first testing the subspaces and rejecting $t$ if $p<1$. Concentration then attains the ensemble upper bound.

For necessity, dephase each vector of a product of optimal ensembles in its Schmidt basis to obtain a feasible mixture in Eq.~\eqref{rletter}. At equality no feasible perturbation lowers the relative entropy. \revised{Three-copy equality forces nonorthogonal components to share a pure factor. Orthogonal components must be locally orthogonal at four-copy equality, or already at three-copy equality on $3\times d$ (Sec.~\ref{tripletest}).}

On a qubit or qutrit, entangled supports intersect. Diagonalizing groups with a common marginal gives orthogonal sectors on the other side. For $\kappa\le8$, Eq.~\eqref{kernelletter} and the overlap constraints exclude nonorthogonal pairs with distinct supports on both sides. At rank two or $\kappa=9$ a common factor can be necessary. See Eq.~\eqref{nineex} for the latter case and Sec.~\ref{classproofmain} for the full proof.
\end{proof}

In the opening example, replacing Bob's erasure flag with a maximally mixed qubit hides which pairs survived, leaving an entangled but irreversible state for $1/3<p<1$. In Eq.~\eqref{factorform}, take $p=1$ and attach to a Bell pair either of two nonorthogonal labels, $\ket{00}$ or $\ket{++}$, where $\ket{+}=(\ket{0}+\ket{1})/\sqrt2$. Discarding the labels leaves the pair intact.

For $2\times d$ states, each entangled component fills Alice's qubit, so Bob alone can distinguish the sectors in Eq.~\eqref{sectorform}. No EOF-optimal ensemble is needed. Bob chooses a projective measurement that preserves $\rho$ on average and admits no further refinement with this property. The state is reversible exactly when every nonzero outcome leaves a separable state or a pure entangled state. For a known entangled input with $d\le5$, linear algebra and partial transposition suffice (Sec.~\ref{test}).

For every reversible $2\times d$ state, one-way communication from Bob to Alice suffices to attain the full rate. Two qutrits are the smallest system in which a reversible state can require two-way communication. Suppose a Bell pair arrives intact with probability $1/3$. Otherwise, one qubit chosen uniformly at random is replaced by an erasure flag. By comparing flags, Alice and Bob identify every intact pair. With arrows indicating the allowed direction of classical communication, we find
\begin{equation}\label{qutritrates}
 \ED^{\to}=\ED^{\leftarrow}=0,\qquad \ED=\EC=\tfrac{1}{3}.
\end{equation}
No reversible two-qutrit state gains more than $1/3$ ebit per copy over its better one-way rate (Sec.~\ref{directions}).

\revised{Rank-two states on $2\times4$, $3\times3$, and $4\times4$ first violate $R_k=k\EF$ at $k=2,3,4$, respectively (Theorem~\ref{counter} and Sec.~\ref{hierarchy}).} Yet in the families of Theorem~\ref{classification}, reversibility is equivalent to being LOCC-flagged on one copy. The parties restore the normalized noise on failure and, in Eq.~\eqref{factorform}, the labels $\tau$ on success. In each case they prepare a randomly chosen pure product component and record their choice, preserving $\rho$ on average.

\topic{Reversibility beyond fixed-block preprocessing.}
Beyond these families, can LOCC on a fixed block followed by hashing always attain the full rate, perhaps with a pure catalyst? A pure catalyst must be returned exactly and uncorrelated with the output on each branch. In correlated catalysis the output may retain correlations with the catalyst~\cite{GKS,Ao}. Here we even allow the pure auxiliary to be consumed. As in the breeding protocol~\cite{BDSW}, we deduct its full entanglement to obtain the net yield.

For $\omega_{AB}$ let $I_c(\omega)$ be the largest of $0$, $S(B)-S(AB)$ and $S(A)-S(AB)$. Define
\begin{equation}\label{qopt}
 Q(\tau)=\sup_{\Lambda\in\mathrm{LOCC}} I_c(\Lambda(\tau)),\quad
 Q_n(\rho)=Q(\rho^{\otimes n}).
\end{equation}
We allow trace-preserving LOCC of any finite depth and output dimension. For pure outputs with a shared label, the coherent information $I_c$ equals the mean entanglement. Hashing~\cite{DW} and entropy continuity~\cite{Winter,Cornelio} give
{\postdisplaypenalty=10000
\[
 \frac{Q_n(\rho)}{n}\le\ED(\rho),\qquad
 \lim_{n\to\infty}\frac{Q_n(\rho)}{n}=\ED(\rho).
\]}
If $\rho$ is reversible, must equality hold for some finite $n$?

The irreversibility criterion of Cornelio \emph{et al.}~\cite{Cornelio} assumes that finite blocks attain both rates. We give a reversible state for which no finite block attains the distillation rate, even with a fixed pure catalyst.

\begin{theorem}[Reversibility without finite-block saturation]\label{unbounded}
There is a rank-27 state $\rho_\star$ on $\mathbb C^{11}\otimes\mathbb C^{34}$ with
\begin{equation}\label{commonrate}
 \ED(\rho_\star)=\EC(\rho_\star)=\EF(\rho_\star)=e=\frac{10\log_2 3+17}{27}.
\end{equation}
For every positive integer $n$ and every finite-dimensional pure state $\chi$ of entanglement $E(\chi)$,
\begin{equation}\label{netblock}
 Q\bigl(\rho_\star^{\otimes n}\otimes\pr{\chi}\bigr)-E(\chi)<ne .
\end{equation}
For each fixed $n$, the supremum of the net yield over all finite-dimensional pure auxiliary states is $ne$, but no such state attains it.
\end{theorem}

\begin{proof}[Proof sketch]
Form $\rho_z$ by uniformly mixing ten maximally entangled vectors of Schmidt rank three and seventeen of rank two. The first ten form five pairs linked by a phase $|z|=1$. The mean entanglement is $e$.

\emph{Approaching the rate.} To align each pair without distinguishing its members~\cite{Cohen,YDY}, Alice uses a shift $U$ and a phase operator $V$ satisfying $VU=\omega UV$ on a maximally entangled auxiliary of Schmidt rank $s$. Bob corrects the outputs using her record. Each branch returns the auxiliary exactly. Only the fifth pair can incur error, which vanishes as the nearest $s$th root of unity $\omega$ approaches $z$. Thus the net yield approaches $ne$. At $z=1$ no loan is needed, and at $z=-1$ one Bell pair suffices.

Without a loan, start at $s=1$. With probability $25/27$, the parties add an exact output to the auxiliary, at least doubling $s$. Otherwise they save the imperfect output for hashing. After $j$ increases the expected loss before the next is $O((j+1)4^{-j})$. This summable loss gives $\ED=e$.

\emph{The obstruction at fixed dimension.} At fixed $n,\chi$, approaching $ne$ forces both entanglement loss and the conditional mutual information between the hidden label and the sender given the receiver to vanish on average over LOCC records. By compactness and equality in strong subadditivity~\cite{HJPW}, refining the record then makes residual mixing vanish.

For one copy, stop when a component's normalized local weight first drops to half its initial value or below. Conditional averaging carries bilinear constraints on the final measurement effects back to this point. The rank-two components force all five pairs to align. This requires unitaries satisfying $VU=zUV$ on each eigenspace of the auxiliary's reduced state with positive eigenvalue. Taking determinants gives $z^m=1$ for each such multiplicity $m$.

Conditioning on all $n-1$ remaining components having rank two or all having rank three multiplies $m$ by $2^{n-1}$ or $3^{n-1}$. Coprimality again forces $z^m=1$. Choose $\rho_\star=\rho_{z_\star}$ with $z_\star=(3+4\mathrm i)/5$. Since $z_\star+z_\star^{-1}=6/5$ is a noninteger rational, $z_\star$ cannot be a root of unity (Sec.~\ref{appblock}).
\end{proof}

How large is the loss for $\rho_\star$ at finite block sizes? Combining Eq.~\eqref{netblock} for a product auxiliary with the unassisted protocol above gives, for every $n\ge1$,
\begin{equation}\label{strictblock}
 0<ne-Q_n(\rho_\star)<0.05\ \text{ebits}.
\end{equation}
Theorems~\ref{bridge} and~\ref{unbounded} reveal an asymmetry. An optimal single-copy ensemble fixes the preparation cost of any reversible state. For $\rho_\star$, unassisted LOCC preprocessing and hashing fall short of this rate by less than $0.05/n$ ebits per copy.

The strict loss in Eq.~\eqref{strictblock} answers the question of Chitambar \emph{et al.}~\cite{CFH}. No finite tensor power of $\rho_\star$ is LOCC-flagged. Otherwise the labeled pure outputs would form an ensemble of $\rho_\star^{\otimes n}$, implying $Q_n(\rho_\star)\ge\EF(\rho_\star^{\otimes n})=ne$ by Theorem~\ref{bridge}. Thus a general classification cannot require lossless pure-state recovery even on finite blocks.

\topic{\genericedit{Generic and exponential irreversibility.}}
In Theorem~\ref{unbounded} the loss is positive at every finite block size, yet the loss per copy vanishes by Eq.~\eqref{strictblock}. \genericedit{How common is a gap between the asymptotic rates, and when does it force both conversions to fail exponentially at a common Bell-pair rate~\cite{Kondra}?}

\genericedit{By Theorem~\ref{bridge}, reversibility forces $R_3=3\EF$. For an entangled state, this equality requires local projections that map its support onto an entangled ray contained in it. A dimension count shows that such supports form a Haar-null set at each rank $m\ge2$ (Sec.~\ref{genericsupport}).}

\genericedit{To see how a gap between the rates affects both conversions, we compare their fidelities at a common rate $R>0$. Let} $\Phi_{K_n}$ be a maximally entangled state of Schmidt rank $K_n=\lfloor 2^{nR}\rfloor$. Let $\ft(n,R)$ and $\fp(n,R)$ denote the optimal squared fidelities under LOCC for distilling $\Phi_{K_n}$ from $\rho^{\otimes n}$ and preparing $\rho^{\otimes n}$ from $\Phi_{K_n}$, respectively.

\par\noindent\begin{minipage}{\linewidth}
\begin{theorem}[\genericedit{Generic and exponential irreversibility}]\label{expcriterion}
\lefthyphenmin=3\relax\righthyphenmin=3\relax
\genericedit{For any finite local dimensions, reversible entangled states form a set of measure zero at each fixed rank $2\le m\le d_A d_B$. More precisely, for Haar-almost every $m$-dimensional subspace $S$, every entangled state with support exactly $S$ satisfies $\ED<\EC$.}\par\nopagebreak[4]
\smallskip
\genericedit{For states with such supports and those in Table~\ref{overview}, \mbox{$\ED<\EC$} if and only if there exists a nonempty open interval $I$ of positive rates on which both optimal fidelities decay exponentially. Specifically, for each $R\in I$, there exists a constant $\xi(R)>0$ such that}
\begin{equation}\label{expfidelity}
 \genericedit{\max\{\ft(n,R),\fp(n,R)\}\le 2^{-n\xi(R)}}
\end{equation}
\genericedit{for all sufficiently large $n$.}
\end{theorem}

\end{minipage}\par\smallskip
\genericedit{To specify the interval $I$, take $k=3$ for entangled states with the generic supports above. For irreversible states in Table~\ref{overview}, Theorem~\ref{classification} gives $R_k/k<\EF$ for some finite $k$. In either case, set $U_k=\min\{\Esq,R_k/k\}$. If $U_k=\EC$, then $\Esq=\EC$ and Theorem~\ref{bridge} gives $\EF=\EC$, contradicting $R_k/k<\EF$. Thus $U_k<\EC$, and we can take $I=(U_k,\EC)$.}

Each rate in $I$ is too high for distillation and too low for preparation. By Eq.~\eqref{expfidelity}, even collective processing of all $n$ copies cannot sustain a fixed positive fidelity in either direction. \genericedit{The distillation bound holds even for operations that completely preserve positivity under partial transpose. Section~\ref{exp} proves Theorem~\ref{expcriterion} using exponential strong converses for preparation~\cite{Schmitt} and distillation~\cite{Lami}.}

\topic{Conclusion and discussion.}
We proved that reversibility in any finite dimension forces $\EF(\rho^{\otimes k})=k\EF(\rho)$ for every $k$. Thus an optimal single-copy ensemble fixes the preparation cost. In the families we classified, single-copy LOCC followed by concentration also recovers the full rate. For our reversible $11\times34$ state, fixed-block preprocessing and hashing fall short even with a fixed finite-dimensional pure catalyst. The loss per copy vanishes as the block grows. \genericedit{We also showed that at every fixed rank above one, entangled states are exponentially irreversible outside a set of measure zero. In the classified families, any gap between the two rates guarantees a common open interval on which both optimal fidelities decay exponentially with the number of copies. This holds even when the parties process all copies jointly.}

A general structural classification remains open. Can every reversible state, like $\rho_\star$, approach the full rate on one copy using pure catalysts of increasing dimension that are returned exactly?

\begin{acknowledgments}
\emph{Acknowledgments.}---We set the research objectives and directed the proof strategy. OpenAI Codex (GPT-6.3 Astra) assisted with parts of the derivations and their verification, numerical consistency checks, literature searches, and manuscript preparation. We take full responsibility for this work.

This work was supported by the National Natural Science Foundation of China (Grants No.~12475009 and No.~12075001), Anhui Provincial Key Research and Development Plan (Grant No.~2022b13020004), Anhui Province Science and Technology Innovation Project (Grant No.~202423r06050004), Anhui Provincial University Scientific Research Major Project (Grant No.~2024AH040008), and the Anhui Provincial Natural Science Foundation (Grant No.~2508085ZD001).
\end{acknowledgments}

\onecolumngrid
\clearpage
\fontsize{10.95}{13.35}\selectfont
\setlength{\parindent}{1.25em}
\setlength{\parskip}{0.1em}
\setlist[enumerate]{topsep=4pt,itemsep=3pt,parsep=0pt,leftmargin=2.25em}
\setcounter{secnumdepth}{3}
\setcounter{section}{0}
\setcounter{equation}{0}
\setcounter{theorem}{0}
\setcounter{prop}{0}
\renewcommand{\thesection}{S\arabic{section}}
\renewcommand{\thesubsection}{\thesection.\arabic{subsection}}
\renewcommand{\thesubsubsection}{\thesubsection.\arabic{subsubsection}}
\renewcommand{\theequation}{S\arabic{equation}}
\renewcommand{\thetheorem}{S\arabic{theorem}}
\renewcommand{\thelemma}{S\arabic{lemma}}
\renewcommand{\thecorollary}{S\arabic{corollary}}
\renewcommand{\theprop}{S\arabic{prop}}
\makeatletter
\renewcommand{\p@subsection}{}
\renewcommand{\p@subsubsection}{}
\makeatother
\renewcommand{\theHsection}{supp.\arabic{section}}
\renewcommand{\theHsubsection}{\theHsection.\arabic{subsection}}
\renewcommand{\theHsubsubsection}{\theHsubsection.\arabic{subsubsection}}
\renewcommand{\theHequation}{supp.\arabic{equation}}
\providecommand{\theHtheorem}{}
\renewcommand{\theHtheorem}{supp.\arabic{theorem}}
\providecommand{\theHprop}{}
\renewcommand{\theHprop}{supp.\arabic{prop}}
\raggedbottom
\clubpenalty=10000
\widowpenalty=10000
\phantomsection
\pdfbookmark[0]{Supplemental Material}{supplemental-material}
\begin{center}
{\large\bfseries Supplemental Material for\\[4pt]
\papertitle\par}
\vspace{5pt}
Dong-Dong Dong, Xue-Ke Song, Liu Ye, and Dong Wang
\end{center}

\pdfbookmark[1]{Contents}{suppcontents}
\begin{center}\textbf{Contents}\end{center}
\begingroup
\newcommand{\smrow}[2]{\noindent\makebox[2.6em][l]{\textbf{\ref{#1}}}\hyperref[#1]{\textcolor{black}{#2}}\nobreak\dotfill\hspace{0.45em}\pageref{#1}\par}
\smrow{general}{Proof of Theorem 1. Reversibility and single-copy formation}
\smrow{classproofmain}{Proof of Theorem 2. Structural classification}
\smrow{appblock}{Proof of Theorem 3. Reversibility without finite-block saturation}
\smrow{basic}{A four-copy bound in arbitrary dimensions}
\smrow{rigidity}{Structure of an optimal ensemble}
\smrow{qutrit}{A qutrit and a finite-dimensional partner}
\smrow{results}{Reversibility and a two-copy criterion for a qubit}
\smrow{ranks}{Small rank and small kernel in arbitrary dimensions}
\smrow{exp}{Proof of Theorem 4. \genericedit{Generic and exponential irreversibility}}
\endgroup
\medskip
\noindent Unprefixed theorem, proposition, and equation numbers refer to the Letter. Section~\ref{kernelbound} proves Proposition~\ref{kernelprop}. Sections~\ref{basic}--\ref{ranks} supply the structural results used in Sec.~\ref{classproofmain}.

\section{Proof of Theorem 1. Reversibility and single-copy formation}\label{general}
For systems $A,B$ of dimensions $d_A,d_B$, write $[\psi]=\pr{\psi}$ and $E(\psi)=S(\Tr_B[\psi])$. We measure entropy in bits. The minimum in Eq.~\eqref{ef} is attained with finitely many pure states by compactness and Carath\'eodory's theorem.
We use $S(X|Z)=S(XZ)-S(Z)$ and $I(X:Y|Z)=S(X|Z)-S(X|YZ)$. Omitting the conditioning system gives the mutual information. In particular~\cite{CW},
\[
 \Esq(\rho)=\tfrac12\inf_{\omega_{ABZ}:\,\omega_{AB}=\rho} I(A:B|Z)_\omega .
\]
The infimum runs over finite-dimensional extensions with no common upper bound on $\dim Z$. We use convexity of $\Esq$ and its upper bound $I(A:B)/2$ from the trivial extension.

To prove Theorem~\ref{bridge} we establish a uniform bound for a collection of pairs, allowing arbitrary correlations. We first analyze one pure branch, then construct the local measurements that allow this analysis to be averaged over a long block. The resulting estimate is Proposition~\ref{marginal}.
\subsection{Two recoveries on a pure branch}\label{recoverysec}
For a pure state $\gamma$ on $ABRT$ set
\[
 u=I(A:T|B)_\gamma,\qquad v=I(B:R|A)_\gamma .
\]
Our objective is to bound $\EF(\gamma_{AB})-I(A:B)_\gamma/2$ from above when $u+v$ is small. The dimensions of $R$ and $T$ will grow with the block length. We therefore reduce both recovery problems to the same fixed compact domain.

Write $Q=AB$, $D=d_A d_B$ and $d(\tau,\nu)=\|\tau-\nu\|_1/2$. We may assume $d_A,d_B\ge2$. For later use define
\begin{equation}\label{moduli}
 w(t)=\sqrt{1-2^{-t}},\qquad
 \omega(e)=2e\log_2 D+(1+e)h_2\!\left(\frac e{1+e}\right)
\end{equation}
for $t\ge0$, $0\le e\le1$, where $h_2$ is binary entropy in bits. Both functions are increasing and concave. At trace distance $e$, conditional entropies of $Q$ differ by at most $\omega(e)$, irrespective of the dimension of the conditioning system~\cite{Winter}.

Consider isometries $V:A\to AK$ and $W:B\to BL$, with $\dim K=d_A^2$ and $\dim L=d_B^2$. For a state $\sigma$ on $Q$, put
\[
 \alpha_{QK}=V\sigma V^\dagger,\qquad
 \beta_{QL}=W\sigma W^\dagger .
\]
Identity actions on other systems are implicit. For any product of local orthogonal projections $F=P_A\otimes P_B$, define the probability-weighted conditional entropy
\[
 s_F(K;\alpha)=p S(Q|K)_{F\alpha F/p},\qquad p=\Tr F\alpha ,
\]
with value zero at $p=0$. Define $s_F(L;\beta)$ using its own success probability. Introduce
\begin{equation}\label{penalty}
 \mathcal P(\sigma,V,W)=\tfrac12\max\left\{
 d(\alpha_Q,\sigma)+d(\beta_Q,\sigma),\
 \max_F\big[s_F(K;\alpha)+s_F(L;\beta)\big]\right\}.
\end{equation}
The first term tests whether both isometries preserve the state of $AB$. The second tests purity of the shared part of each block that is left invariant. To see continuity, record success in a classical flag and reset $Q$ to a fixed pure state on failure. Then $s_F$ is the conditional entropy of $Q$ given the flag and the environment. This also shows that processing the environment can only increase $s_F$. The projections form a compact set.

\begin{lemma}\label{localrec}
For $\sigma=\gamma_Q$ there are $V,W$ with
\begin{equation}\label{smallP}
 \mathcal P(\sigma,V,W)\le\omega\!\left(w((u+v)/2)\right).
\end{equation}
Conversely, for any $\sigma,V,W$ with $\mathcal P=0$ one has $\EF(\sigma)\le I(A:B)_\sigma/2$.
\end{lemma}
\begin{proof}
The recovery theorem~\cite{FR} applied to $v$ gives a channel from $A$ to $AR$ recovering $\gamma_{QR}$ from $\sigma$ to trace distance at most $w(v)$. Here we used the bound $2^{-v/2}$ on root fidelity and the fidelity--distance inequality. Take a minimal Stinespring isometry of the reduced channel $A\to A$. Its environment has dimension at most $d_A^2$. By uniqueness of minimal dilations~\cite{Stine}, a dilation of the original recovery is obtained by applying an isometry to this environment. Tracing out the extra output and extending arbitrarily on unused dimensions gives a channel $\mathcal N:K\to R$. Thus there is a $V$ as above, and analogously a $W$ and a channel $\mathcal M:L\to T$, such that
\[
 d(\mathcal N(\alpha),\gamma_{QR})\le w(v),\qquad
 d(\mathcal M(\beta),\gamma_{QT})\le w(u).
\]
Only the two fixed-size isometries will enter a compactness argument. The channels $\mathcal N$ and $\mathcal M$ need no common output space or joint realization.

Tracing out the environments bounds the first term in Eq.~\eqref{penalty}. For each $F$, the flagged operation and Eq.~\eqref{moduli} give
\[
 s_F(K;\alpha)\le s_F(R;\mathcal N(\alpha))
 \le s_F(R;\gamma_{QR})+\omega(w(v)).
\]
The other side gives $s_F(T;\gamma_{QT})+\omega(w(u))$. On the actual pure state the same filter has the same probability in both terms. The two conditional entropies cancel by purity on success. Concavity and $\omega(e)\ge e$ prove Eq.~\eqref{smallP} without dividing by a possibly small success probability.

Now suppose $\mathcal P=0$. Then $\alpha_Q=\beta_Q=\sigma$. Invariance of mutual information under an isometry gives
\[
 I(K:B|A)_\alpha=I(AK:B)_\alpha-I(A:B)_\alpha=0,
 \qquad I(L:A|B)_\beta=0.
\]
The structure theorem for equality in strong subadditivity~\cite{HJPW} supplies decompositions
$A=\bigoplus_i a_i\otimes A_i$ and $B=\bigoplus_j B_j\otimes b_j$ on the occupied supports, with
\[
 \alpha=\bigoplus_i p_i\alpha^i_{a_iK}\otimes\chi^i_{A_iB},
 \qquad
 \beta=\bigoplus_j q_j\xi^j_{AB_j}\otimes\beta^j_{b_jL}.
\]
The two decompositions act on opposite parties. Their common marginal is block diagonal in both indices. In a joint block of probability $p_{ij}>0$, the normalized reductions must be
\begin{align*}
 \sigma^{ij}&=\alpha^i_{a_i}\otimes\theta^{ij}_{A_iB_j}\otimes\beta^j_{b_j},\\
 \alpha^{ij}&=\alpha^i_{a_iK}\otimes\theta^{ij}_{A_iB_j}\otimes\beta^j_{b_j},&
 \beta^{ij}&=\alpha^i_{a_i}\otimes\theta^{ij}_{A_iB_j}\otimes\beta^j_{b_jL}.
\end{align*}
Indeed the first decomposition factors out $a_i$ and the second factors out $b_j$ from the same conditional marginal. Tracing both out identifies $\theta^{ij}$.

Keep $A_i,B_j$ and project $a_i,b_j$ onto eigenvectors of their states with positive eigenvalues. Set the projection to zero on the other sectors. For this $F$ the weighted sum in Eq.~\eqref{penalty} equals $2pS(\theta^{ij})$ with $p>0$. It must vanish. Thus each $\theta^{ij}$ is pure. Convexity bounds $\EF(\sigma)$ by $\sum_{ij}p_{ij}S(\theta^{ij}_{A_i})$. Local reading of the two block indices and the mutual information chain rule give
\[
 I(A:B)_\sigma\ge \sum_{ij}p_{ij}I(A_i:B_j)_{\theta^{ij}}
 =2\sum_{ij}p_{ij}S(\theta^{ij}_{A_i}).
\]
This proves the claim.
\end{proof}

For $z>0$ put
\begin{equation}\label{compact}
 B(z)=\max_{\sigma,V,W}\left\{\EF(\sigma)-\tfrac12 I(A:B)_\sigma-z\mathcal P(\sigma,V,W)\right\}
\end{equation}
on the fixed domain just described. A pure product state with blank environments gives zero. At each maximizer $\mathcal P\le M/z$, where $M=\log_2\min(d_A,d_B)$. Compactness, continuity of EOF in fixed dimension~\cite{Nielsen} and Lemma~\ref{localrec} show that $B(z)\to0$ as $z\to\infty$. Indeed any limiting maximizer has $\mathcal P=0$, and its unpenalized difference is nonpositive. In particular, for all pure branches, uniformly in $R,T$,
\begin{equation}\label{branchcost}
 \EF(\gamma_Q)\le\tfrac12 I(A:B)_\gamma+B(z)+z\omega(w((u+v)/2)).
\end{equation}

\subsection{Reading a quantum conditioning system}\label{reading}
We next replace part of each local environment by a classical record. The loss is controlled by measuring groups in sequence, as in arguments for the emergence of classical information~\cite{QR}. We give the estimates since the groups need not have bounded dimensions.

\begin{lemma}\label{groups}
For every state on $QG_1\cdots G_m$, there exists a measurement of $G_1\cdots G_m$ with classical record $X$ that satisfies
\begin{equation}\label{groupineq}
 \frac1m\sum_{j=1}^m I(Q:G_j)\le I(Q:X)+\eta_m,\qquad
 \eta_m=\omega\!\left(\min\{1,D^2\sqrt{(\ln D)/(2m)}\}\right).
\end{equation}
The measurement can retain all residual systems and have a single Kraus operator for each complete record.
\end{lemma}
\begin{proof}
At step $j$, condition on the previous outcomes $X_{<j}$. In the conditional state $\tau$ put $\Delta=\tau_{QG_j}-\tau_Q\otimes\tau_{G_j}$. Expand $\Delta=\sum_a H_a\otimes K_a$ in the Hilbert--Schmidt orthonormal Hermitian basis on $Q$ consisting of diagonal matrix units and normalized real and imaginary off-diagonal combinations. Then $\|H_a\|_1\|H_a\|_\infty=1$. By the triangle inequality some $a$ has
$\|K_a\|_1/\|H_a\|_\infty\ge\|\Delta\|_1/D^2$.
Measure the sign of $K_a$, assigning its kernel to either outcome. Testing the resulting correlation with $H_a/\|H_a\|_\infty$ times the recorded sign and applying Pinsker's inequality in bits gives
\[
 I(Q:Z_j)_\tau\ge\frac{\|\Delta\|_1^2}{2D^4\ln2}
\]
for this outcome $Z_j$. The product of the successive projectors specifies one Kraus operator on each path.

For the entire record $X$ the chain rule gives $\sum_j I(Q:Z_j|X_{<j})=I(Q:X)\le\log_2 D$. By Cauchy--Schwarz the mean of $\|\Delta\|_1/2$ over a uniform $j$ and its preceding outcomes is at most the argument of $\omega$ in Eq.~\eqref{groupineq}. The conditional entropy continuity bound applied to $\tau$ and $\tau_Q\otimes\tau_{G_j}$ therefore gives $m^{-1}\sum_j I(Q:G_j|X_{<j})\le\eta_m$. Averaged over earlier outcomes, the marginal on $QG_j$ is unchanged. Hence
\[
 I(Q:G_j)\le I(Q:X_{<j})+I(Q:G_j|X_{<j})
 \le I(Q:X)+I(Q:G_j|X_{<j}),
\]
which proves the assertion.
\end{proof}

\para{Using both records on the same branch}
On a pure input $\psi_{ABRT}$, let Alice measure a subsystem $R_0$ of $R$, recording $X$, and let Bob measure $T_0$ of $T$, recording $Y$. Write $R',T'$ for the entire residual systems. The two instruments are chosen before either record is read. They may adapt to their own earlier outcomes. Define
\[
 \delta_A=I(AB:R_0)-I(AB:X),\qquad
 \delta_B=I(AB:T_0)-I(AB:Y).
\]
Then
\begin{align}
 I(A:BT'|XY)&\le I(A:BT|R_0)+\delta_A,\label{afterA}\\
 I(B:AR'|XY)&\le I(B:AR|T_0)+\delta_B.\label{afterB}
\end{align}
In particular, we need no monotonicity under a channel on the conditioning register. In Eq.~\eqref{afterA} the right side minus the left side equals
\begin{align*}
 &\big[I(A:BTR_0)-I(A:BTX)\big]+\big[I(B:R_0|A)-I(B:X|A)\big]\\
 &\quad+\big[I(A:BT|X)-I(A:BYT'|X)\big]+I(A:Y|X).
\end{align*}
The first two differences are nonnegative under the channel $R_0\to X$, the third under $T\to YT'$, and the last term by strong subadditivity. Interchanging the parties proves Eq.~\eqref{afterB}. The coefficient of $\delta_A$ is sharp. Measuring the third qubit of $(\ket{000}+\ket{111})/\sqrt2$ on $ABR_0$ in the Hadamard basis raises $I(A:B|R_0)=1$ to $I(A:B|X)=2$, with $\delta_A=1$.

With a single Kraus operator per record, both left sides refer to the same ensemble of pure branches
\[
 \sqrt{p_{xy}}\,\ket{\gamma_{xy}}
 =(\id_{AB}\otimes K_x\otimes L_y)\ket\psi .
\]
On averaging over $x,y$ the marginal on $AB$ is unchanged. These instruments are tools for bounding a convex roof. They may depend on a chosen ensemble label, which need never be available to a distillation protocol.

\subsection{A cost bound uniform in the number of pairs}\label{uniformsec}
Consider any state $\Omega$ on $n$ pairs $A_iB_i$, each of dimensions $d_A,d_B$, with marginals $\Omega_i$. No independence is assumed. Let
\begin{equation}\label{averages}
 \bar s=\frac1n\sum_i\Esq(\Omega_i),\quad
 \bar\Delta=\frac1n\sum_i\EF(\Omega_i)-\bar s,\quad
 g=\frac{\EF(\Omega)}n-\bar s,\quad G=\frac{\EC(\Omega)}n-\bar s .
\end{equation}
For integers $m\ge2$ and $\ell\ge1$, define
\[
 c=\frac{m^\ell-1}{\ell(m-1)},\qquad
 a=\frac{\log_2 D}{2\ell}+\frac{\eta_m}{2}.
\]
Here $a$ bounds the cost of replacing quantum systems by records and $c$ accounts for the sampling weights. For $z>0$ set
\[
 \Psi_z(t)=\max_{0\le y\le t}\{t-y+z\omega(w(2y))\},\qquad t\ge0 .
\]
This function is continuous, vanishes at zero and satisfies $\Psi_z(t+s)\ge\Psi_z(t)+s$ for $s\ge0$.

\begin{prop}[Uniform marginal estimate]\label{marginal}
For all $n,\Omega$ one has $G\ge0$ and
\begin{equation}\label{uniform}
 \boxed{\displaystyle\bar\Delta\le B(z)+\Psi_z(cG+a).}
\end{equation}
Consequently, at fixed local dimensions, $\bar\Delta\ge\epsilon>0$ implies a strictly positive lower bound on $G$ independent of $n$.
\end{prop}
\begin{proof}
\para{The initial ordering}
Draw a pure state $\psi$ from an optimal ensemble for $\Omega$ and a uniform position $i$. Write $A=A_i$, $B=B_i$, and let $R,T$ be the other systems of Alice and Bob respectively. Given a set $S$ of other positions, $R_S$ denotes Alice's systems there. Choose $S_0$ as the set preceding $i$ in an independent uniform permutation. By the mutual information chain rule on Alice's side and purity,
\begin{equation}\label{firstorder}
 \mathbb E I(A:BT|R_{S_0})_\psi
 =\frac1n\mathbb E_\psi I(A_1\cdots A_n:B_1\cdots B_n)_\psi
 =2\EF(\Omega)/n .
\end{equation}
For each fixed size $r$ let $U_r$ be the same expectation with a uniform $r$-element set. Then $U_r\ge2\bar s$. Indeed, discard $T$ and for fixed $i$ include the ensemble label and the set label with $R_S$ in the conditioning system. This is an extension of $\Omega_i$, with conditional mutual information equal to the corresponding average. Now average over $i$. Thus the excesses $U_r-2\bar s$ are nonnegative and their uniform average over $0\le r<n$ is $2g$.

\para{A finite choice of scales}
Give each position of $S_j$ an independent uniform color from $1,\ldots,m$. Form $S_{j+1}$ by choosing one uniform color and keeping only its positions. Empty sets are allowed. Conditional on its size, the set remains uniform. Its size probabilities satisfy
\[
 \pi_0(r)=1/n,\qquad
 \pi_{j+1}(r)=\sum_{k=r}^{n-1}\pi_j(k)\binom{k}{r}m^{-r}(1-1/m)^{k-r}.
\]
The sum of the binomial weights over $k=r,\ldots,\infty$ is $m$, by the binomial series. Hence $\pi_j(r)\le m^j/n$. At a uniformly chosen depth $J\in\{0,\ldots,\ell-1\}$ the nonnegative excesses therefore give
\begin{equation}\label{depth}
 \mathbb E I(A:BT|R_{S_J})_\psi\le 2\bar s+2cg.
\end{equation}

\para{The information lost in the measurements}
At the chosen depth take $R_0=R_{S_J}$ in Eq.~\eqref{afterA}. Apply Lemma~\ref{groups} to all $m$ color groups of this set, to obtain $X$. Put $f_j=\mathbb E I(AB:R_{S_j})_\psi$. The average information of a color group at step $j$ is $f_{j+1}$. Thus
\[
 \mathbb E\delta_A\le\frac1\ell\sum_{j=0}^{\ell-1}(f_j-f_{j+1})+\eta_m
 \le \frac{\log_2 D}{\ell}+\eta_m=2a .
\]
For the second inequality, the predecessor set has the same law as its complement. Weak monotonicity gives
$I(Q:R_S)+I(Q:R_{S^c})\le2S(Q)$, so $f_0\le\log_2 D$. Perform the entire sampling independently on Bob's side for the same $i,\psi$. Both Eq.~\eqref{depth} with the parties interchanged and the same estimate on $\mathbb E\delta_B$ hold.

\para{Combining the two bounds}
Include the joint outcomes in the expectation and write $\gamma$ for a normalized output branch. Use $u,v$ of Sec.~\ref{recoverysec} with environments $R',T'$. Let
\[
 x=\tfrac12\mathbb E I(A:B)_\gamma-\bar s,\qquad y=\tfrac14\mathbb E(u+v).
\]
At each $i$ the average marginal is $\Omega_i$, so convexity and the trivial extension for $\Esq$ give $x\ge0$. The left sides of Eqs.~\eqref{afterA} and~\eqref{afterB}, after averaging, are $2(\bar s+x)+\mathbb E u$ and $2(\bar s+x)+\mathbb E v$. Each is at most $2\bar s+2cg+2a$. It follows that
\[
 x+y\le cg+a .
\]
Using convexity of EOF, Eq.~\eqref{branchcost} and concavity of $\omega\circ w$, we obtain
\[
 \bar\Delta\le B(z)+x+z\omega(w(2y))\le B(z)+\Psi_z(cg+a).
\]

\para{Regularization}
Apply this inequality to $\Omega^{\otimes k}$ viewed as $nk$ pairs. The marginal averages stay fixed. With $m,\ell,z$ fixed, the nonnegative excess $g$ tends to $G$ as $k\to\infty$, proving Eq.~\eqref{uniform}. Given $\epsilon>0$, first choose $z$ with $B(z)<\epsilon/4$, then $\ell,m$ large enough that $\Psi_z(a)<\epsilon/4$. For these fixed choices, continuity now forces $G$ to be bounded away from zero if $\bar\Delta\ge\epsilon$. In particular, for a single pair $G=0$ forces $\bar\Delta=0$, as required in Theorem~\ref{bridge}.
\end{proof}

\begin{proof}[Completion of the proof of Theorem~\ref{bridge}]
For one pair with $\EC=\Esq$, the excess $G$ in Eq.~\eqref{averages} is zero. Proposition~\ref{marginal} then gives $\EF-\Esq=0$. If $\ED=\EC$, Eq.~\eqref{operational} forces $\Esq=\EC$, hence $\ED=\EF$. Conversely, $\ED=\EF$ forces equality throughout Eq.~\eqref{operational}. Were $\EF(\rho^{\otimes k})<k\EF(\rho)$ for any $k$, repeating an optimal decomposition of that block would give $\EC<\EF$.
\end{proof}

The conclusion about tensor powers concerns copies of the same state. Equality $\EC=\Esq$ alone does not imply reversibility. For instance, the flower states of Sen and Lami~\cite{flower} satisfy $\ED\le1<\Esq=\EC$ for flower dimension at least two.

\section{Proof of Theorem 2. Structural classification}\label{classproofmain}

Theorem~\ref{classification}(\ref{structbasic}) requires only the local support form in Eq.~\eqref{sectorform}. Part~(\ref{structextended}) also allows Eq.~\eqref{factorform}. The forms can overlap. The restrictions on the state families enter only the necessity argument.

The first four rows of Table~\ref{overview} follow from Secs.~\ref{results}, \ref{qutrit}, \ref{ranksec}, and~\ref{coranksec}, respectively. The last row covers both $6\le\kappa\le8$ and $\kappa=9$. The proof in Sec.~\ref{ninesec} uses all $k\ge1$ and gives no uniform finite cutoff.

\begin{proof}[Proof of Theorem~\ref{classification}]
By Theorem~\ref{bridge} and Eq.~\eqref{chain}, reversibility implies $R_k=k\EF$ for every positive integer $k$. For the converse, assume the equalities in the applicable row of Table~\ref{overview}.

\para{(\ref{structbasic}) Basic classification}
For a qubit on Alice's side, Theorem~\ref{main} gives Eq.~\eqref{blocks}. Taking $\sep=p_0\sigma_0$ gives Eq.~\eqref{sectorform} with the $Q_i$ mutually orthogonal and $P_i=\id_A$ for every entangled component. For a qutrit, Theorem~\ref{qutritthm} gives Eq.~\eqref{normal}, again of the first form. The noise can now have support in Bob's sector $Q_i$, provided that Alice's support test $P_i$ rejects it.

For $\kappa\le5$, Theorem~\ref{corank} gives Eq.~\eqref{sectorform} with at most one entangled component. For $6\le\kappa\le8$, only Eq.~\eqref{typea} of Theorem~\ref{nine} can occur. Indeed, consider a nonorthogonal pair with distinct supports on both sides. Section~\ref{classproof} gives $\kappa\ge10$ if these are the only entangled rays. Otherwise a third ray is independent of the pair, forcing $\kappa\ge9$ by Eq.~\eqref{kb}. This excludes such pairs. Diagonalizing groups with a common marginal yields Eq.~\eqref{sectorform} with at most two entangled components.

\para{(\ref{structextended}) Extended classification}
For $\rk\rho\le2$, the first alternative of Theorem~\ref{lowrank} gives Eq.~\eqref{sectorform} by moving product terms into $\sep$. Local orthogonality ensures the noise condition. The second gives Eq.~\eqref{factorform} with $p=1$ if the common factor is entangled. Separable states have $m=0$ in Eq.~\eqref{sectorform}. The example in Sec.~\ref{ranksec} shows why rank two already requires both alternatives.

At $\kappa=9$, Theorem~\ref{nine} gives Eq.~\eqref{typea} or Eq.~\eqref{typeb}, corresponding to Eq.~\eqref{sectorform} with $m\le3$ or Eq.~\eqref{factorform} with $0<p<1$, respectively. In the latter case $\Pi_H\sep\Pi_H$ is supported on $\mathcal H_{\rm sys}\otimes\operatorname{span}\{t\}$. This is equivalent to the noise condition in Eq.~\eqref{typeb} since $\Pi\sep\Pi=0$ implies $\Pi\sep=0$ by positivity. Coherences between $H$ and its complement are allowed.

The reversible state in Eq.~\eqref{nineex} admits no local support form, proving that the threshold $\kappa=9$ is sharp.

\para{Recovery by local support tests}
If the $Q_i$ are mutually orthogonal, Bob measures them and their complement. On outcome $i$, Alice tests $P_i$. The signal $[\psi_i]$ passes with certainty, and Eq.~\eqref{sectorform} excludes noise on double success. The parties can exchange roles. For three signals, at least two pairs are orthogonal on the same side. That party tests the support of the signal shared by these pairs, isolating it without disturbing either remaining signal. The other two are distinguished on a side where their supports are orthogonal. Each projection along the path of signal $i$ preserves its local support pointwise, so the final test $P_i\otimes Q_i$ still rejects the noise. On failure the parties prepare a fixed product state.

The resulting pure outputs have mean entanglement $\sum_i p_i E(\psi_i)$. Sorting independent outputs by their classical records and concentrating each class gives this rate~\cite{BBPS}. A product-state decomposition of $\sep$ supplies the matching EOF upper bound. Thus $\ED=\EC=\EF=\sum_i p_i E(\psi_i)$.

\para{Recovery of a common entangled factor}
If $p=1$, discarding the labels leaves $\eta$. Otherwise, both parties first project onto their four-dimensional subspaces. On double success they test the local factors of $t=t_A\otimes t_B$ and reject the joint outcome $[t_A]\otimes[t_B]$. This removes all noise within $H$ and preserves the signal probability since $\supp\tau=t^\perp$. Discarding the labels yields $\eta$ with total probability $p$. All other branches are reset to a product state. Decomposing $\tau$ and $\sep$ into product states and concentrating the successful outputs gives $\EF\le pE(\eta)\le\ED$, as required.
\end{proof}

\revised{The first three copy numbers in Table~\ref{overview} are optimal for their respective families (Theorem~\ref{counter} and Sec.~\ref{hierarchy}). They count copies needed for the Rains test, although a single copy suffices for extraction.} We next ask how large a block extraction can require in general.

\section{Proof of Theorem 3. Reversibility without finite-block saturation}\label{appblock}
\phantomsection\label{ratesblock}
The quantity $Q_n$ in Eq.~\eqref{qopt} optimizes the larger of zero and the two directional coherent informations after a trace-preserving LOCC map on $n$ copies. Limits of protocols of fixed input and output dimensions are included by continuity. Applying the hashing inequality~\cite{DW} to the processed blocks gives $Q_n/n\le\ED$. Conversely, a distillation protocol producing $m_n=O(n)$ Bell pairs with vanishing error has coherent information $m_n-o(n)$ by entropy continuity~\cite{Winter}. Thus $\lim_n Q_n/n=\ED$~\cite{Cornelio}.

We first relate saturation of the ensemble upper bound on $Q$ to pure-state extraction. We then construct the input and give the protocols, including a bound on the total unassisted loss. Finally we characterize all finite-dimensional pure catalysts that permit saturation. Throughout this section $\Phi_r$ denotes the normalized vector $r^{-1/2}\sum_{j=1}^r\ket{jj}$. Tensor factors in a ket are ordered locally when we write a coefficient matrix.

\subsection{Two losses at a fixed block length}
Fix a finite ensemble $\mathcal E=\{p_x,\psi_x\}$ with mixture $\sigma$ and mean entanglement $\eav$. It may already describe a fixed block of copies. Refine each local operation so that every terminal record $t$ of the protocol tree has a single product Kraus operator. Given input $x$, the normalized output is a vector $\zeta_{xt}$. Given only $t$, the state is $\omega_t=\sum_xp(x|t)[\zeta_{xt}]$. Omit zero-probability terms. Define
\[
 L=\eav-\sum_{x,t}p(x,t) E(\zeta_{xt}),\qquad
 J=\sum_t p_t S(\omega_t),\qquad
 \ell(\mathcal E)=\inf_{\rm trees}(L+J).
\]
The first loss is nonnegative by average monotonicity of pure-state entanglement. The second measures the residual mixing given the record.

\begin{lemma}[Attainment as a supremum]\label{losslemma}
For any such ensemble,
\[
 0\le\eav-Q(\sigma)\le\ell(\mathcal E),\qquad
 Q(\sigma)=\eav\ \Longleftrightarrow\ \ell(\mathcal E)=0.
\]
\end{lemma}
\begin{proof}
Consider first $S(B)-S(AB)$. Refining the operations and copying the record to both parties gives the average conditional coherent information. It cannot decrease the objective, by concavity of conditional entropy. For the classical input register $X$ in a branch $t$ the deficit is
\[
 \delta_t=\sum_x p(x|t) E(\zeta_{xt})-S(B)_{\omega_t}+S(AB)_{\omega_t}
 = I(X:A|B)_t=S(\omega_t)-I(X:B)_t .
\]
It lies in $[0,S(\omega_t)]$. The total deficit for this orientation is $L+\sum_t p_t\delta_t$. This proves the inequalities, also allowing the other orientation and zero. If $\eav=0$ the parties can reset to a fixed product vector. Otherwise, equality as a supremum gives a sequence with $L\to0$ and $\sum_t p_t\delta_t\to0$, after passing to a subsequence of fixed orientation.

At $\delta_t=0$ the equality structure of strong subadditivity~\cite{HJPW} gives, on the support of $B$,
\[
 B=\bigoplus_j B_{L,j}\otimes B_{R,j},\qquad
 \omega_{XAB|t}=\bigoplus_j b_j \sigma^j_{XB_{L,j}}\otimes\tau^j_{AB_{R,j}} .
\]
Conditioning on any surviving $x$ gives a pure state. Hence only one summand survives for that $x$, and both factors there are pure. Bob can read $j$ and measure $B_{L,j}$ in a rank-one basis, leaving the known pure state on $AB_{R,j}$ with no loss of entanglement.

For the limiting argument, each local output at a refined leaf can be compressed to the image of the cumulative local Kraus operator. Its dimension is at most the corresponding input dimension. After padding, the posterior ensembles $z$ thus range over a fixed compact product of a probability simplex and finitely many unit spheres. Let $g(z)$ be the infimum, over one additional finite local measurement by Bob, of the additional loss in $L$ plus the \emph{new} residual entropy. For any fixed measurement this quantity is continuous, since weighted entropies extend continuously at probability zero. Hence $g$ is upper semicontinuous, $0\le g\le\log_2|X|$ by doing nothing, and $g=0$ when $\delta=0$. Compactness and continuity of $\delta$ imply $u(a):=\sup_{\delta(z)\le a}g(z)\to0$ as $a\downarrow0$. Appending nearly optimal measurements record by record gives, for every $a,\epsilon>0$,
\[
 \ell(\mathcal E)\le L+u(a)+\frac{\log_2|X|}{a}\sum_t p_t\delta_t+\epsilon .
\]
Take the sequence limit first and then let $a,\epsilon$ tend to zero. No uniformity in the input block length is needed.
\end{proof}

\subsection{A family with 27 orthogonal components}\label{starframes}

For a phase $|z|=1$, let $\mathcal E_z$ be the uniform ensemble of the vectors
\begin{equation}\label{starstate}
 \psi_i=(A_i\otimes B_i)\Phi_{r_i},\qquad
 \rho_z=\frac1{27}\sum_{i=1}^{27}[\psi_i],\qquad
 z_\star=\frac{3+4\mathrm i}{5},\qquad \rho_\star=\rho_{z_\star}.
\end{equation}
Each ordered frame $A_i$ or $B_i$ is an isometry with $r_i$ columns. We give the columns explicitly. Alice's orthonormal basis is
$a,\ell_1,\ell_2,u,v,w,h,p_1,p_2,q_1,q_2$. Write $P=(p_1,p_2)$ and $Q=(q_1,q_2)$, using the same symbols for their spans in local tests. Bob's basis consists of $x_{jk},y_{jk}$ for $1\le j\le5$, $0\le k\le2$, and the four vectors in $H_\pm=(h_1^\pm,h_2^\pm)$.

\para{Ten rank-three components}
Label these $X_j,Y_j$ for $1\le j\le5$. Bob uses $(x_{j0},x_{j1},x_{j2})$ and $(y_{j0},y_{j1},y_{j2})$, respectively. Alice uses $A_X=(a,\ell_1,\ell_2)$ for every $X_j$.

For each $Y_j$, Alice's first column is $a$. Her other two columns are
\begin{equation}\label{familyframes}
\begin{array}{c|cc}
j&\text{second column}&\text{third column}\\ \hline
1&u&\ell_2\\
2&v&\ell_2\\
3&(\ell_1+h)/\sqrt2&(u-\ell_2)/\sqrt2\\
4&(\ell_1+w)/\sqrt2&(v-\ell_2)/\sqrt2\\
5&(u+w)/\sqrt2&(v-zh)/\sqrt2 .
\end{array}
\end{equation}
Only one amplitude of $Y_5$ depends on $z$.

\para{Ten rank-two components along paths}
Put $d_j^\pm=(x_{j0}\pm y_{j0})/\sqrt2$. For each sign, consecutive vertices along each of the two paths
\[
 (h_1^\pm,d_1^\pm,d_2^\pm),\qquad
 (h_2^\pm,d_3^\pm,d_4^\pm,d_5^\pm)
\]
give ordered two-column frames for Bob, one per edge. For the positive sign Alice uses the successive frames $P,Q$ on the first path and $P,Q,P$ on the second. For the negative sign she interchanges $P,Q$.

\para{Seven rank-two components connecting the frames}
The remaining frames are
\begin{equation}\label{connectframes}
\begin{array}{c|cc}
i&A_i&B_i\\ \hline
T_0&P&(x_{11},y_{12})\\
T_j,\ j=1,\ldots,4& Q\ \text{for odd }j,\ P\ \text{for even }j &(x_{j1},x_{j+1,1})\\
L_+&(a,q_1)&H_+\\
L_-&(a,p_1)&H_- .
\end{array}
\end{equation}
Adjacent edges have orthogonal frames on Alice's side. Edges with no common vertex have orthogonal frames on Bob's side. $L_\pm$ overlaps on Bob's side only with the first edge of each path of its sign, where Alice's frames are orthogonal. The $T_j$ use only nonzero column indices on Bob's side, with disjoint supports for a common Alice frame. The ten rank-three components are orthogonal to the paths and the $T_j$ on Alice's side, and to one another and $L_\pm$ on Bob's side. Thus every pair of components has orthogonal local supports on at least one side. In particular, $\rk\rho_z=27$ and $\EF(\rho_z)\le e$.

\subsection{A protocol returning the auxiliary exactly on every branch}\label{seed}

Suppose the parties share $\Phi_s$ with $s\ge1$. They choose any phase $\omega$ with $\omega^s=1$. We suppress the identity on the auxiliary in frame notation and put the main coordinate first. On Alice's auxiliary space, for $\alpha,\beta=\pm1$ set
\[
 U\ket{k}=\alpha\ket{(k+1)\bmod s},\qquad V\ket{k}=\beta\omega^k\ket{k},\qquad 0\le k<s .
\]
Then $VU=\omega UV$. Alice's four Kraus operators are $K_{\alpha\beta}/2$. Here $K=K_{\alpha\beta}$ acts identically on all coordinates except for the replacements
\[
 u\mapsto\ell_1 U,\qquad v\mapsto\ell_1 V,\qquad
 w\mapsto\ell_2 V^\dagger,\qquad h\mapsto\ell_2 U^\dagger .
\]
For example, $u\otimes b$ goes to $\ell_1\otimes Ub$. In each of the two rows receiving three input coordinates the signs are $1,\alpha,\beta$ in some order. Their cross terms vanish on summing over the sign pairs, so $\sum_{\alpha,\beta}K^\dagger K/4=\id$. On every input frame the sum of the squared column norms is unchanged by $K$. Each outcome therefore has probability $1/4$, and Alice announces it.

In the coordinates $(a,\ell_1,\ell_2)$ the images of $A_X$ and $A_{Y_j}$ have matrices $\id_{3s}$ and $R_j(z)$, respectively. Write $O_j=R_j(\omega)$. The first two are $\diag(\id_s,U,\id_s)$ and $\diag(\id_s,V,\id_s)$. For the last three, suppressing identity subscripts, we have
\begin{align}
 R_3&=\id\oplus\frac1{\sqrt2}\begin{pmatrix}\id&U\\U^\dagger&-\id\end{pmatrix},&
 R_4&=\id\oplus\frac1{\sqrt2}\begin{pmatrix}\id&V\\V^\dagger&-\id\end{pmatrix},&
 R_5(z)&=\id\oplus\frac1{\sqrt2}\begin{pmatrix}U&V\\V^\dagger&-zU^\dagger\end{pmatrix}.
 \label{imagesfive}
\end{align}
The first four are unitary. The identity $U^\dagger V=\omega VU^\dagger$ makes $O_5$ unitary as well.

Bob uses the Hermitian involution $H$ acting on the $x_j,y_j$ frames and the auxiliary by the blocks below, and as $\pm\id$ on $H_\pm$ and the auxiliary. His projective measurement has outcomes $\delta=\pm1$,
\begin{equation}\label{bobfirst}
 H_j=\begin{pmatrix}0&\overline{O_j}\\ O_j^{\mathsf T}&0\end{pmatrix},
 \qquad G_\delta=(\id+\delta H)/2 .
\end{equation}
The compression of $G_\delta$ to each rank-three Bob frame and each $T_j$ frame is $\id/2$. For $T_0$ this uses the vanishing $(1,2)$ block of $O_1$. Thus either outcome has probability $1/2$ on each of these inputs. Each $d_j^\pm$ is an eigenvector of sign $\pm$ for every auxiliary vector. Each path edge and $L_\pm$ therefore gives its own sign with certainty.

For $\delta=+1$ Alice first tests $P$, and for $\delta=-1$ she first tests $Q$. On a hit, Bob distinguishes the surviving edges and $T_j$ by their orthogonal image spaces. Indeed, the nonzero column indices stay separate from column zero, and $T_j$ with the same Alice frame use disjoint main indices. On a miss, all first edges of the selected sign have been removed. Bob can now test $H_\delta$ to separate $L_\delta$ without cutting an edge. If this test fails, Alice tests the other frame, and Bob again distinguishes any remaining edges and $T_j$ on a hit. A miss leaves only the rank-three inputs, for which Bob reads $j$ from their mutually orthogonal joint $x_j,y_j$ spaces. These steps need no access to the input label.

Every rank-two input is now identified and has undergone a normalized local isometry on each side. It can be put in the form $\Phi_2\otimes\Phi_s$. Within a surviving rank-three pair Bob uses $\sqrt2 G_\delta B_{X_j}$ as the common isometric frame. Since $G_\delta B_{Y_j}=\delta G_\delta B_{X_j}\overline{O_j}$, the two possible coefficient matrices in the recovered frames are proportional to $\id_{3s}$ and $R_j(z)O_j^\dagger$, with the same normalization $1/\sqrt{3s}$. For $j\le4$ they agree. For $j=5$ the parties apply $D=\diag(\id_s,\id_s,VU)$ and $\bar D$. This leaves the first matrix invariant, and direct multiplication gives
\begin{equation}\label{auxfactor}
 D R_5(z)O_5^\dagger D^\dagger=M(z,\omega)\otimes\id_s,\qquad
 M(z,\omega)=
 \begin{pmatrix}
 1&0&0\\
 0&1&0\\
 0&(\omega-z)/2&(1+z\bar\omega)/2
 \end{pmatrix}.
\end{equation}
The auxiliary is exactly $\Phi_s$ and independent of the output even when $z\ne\omega$. For $Y_5$ the squared overlap of the remaining vector with $\Phi_3$ is
\begin{equation}\label{overlapphase}
 \frac{|\Tr M|^2}{9}=\frac{|5+z\bar\omega|^2}{36}
 =1-\frac5{36}|z-\omega|^2 .
\end{equation}
In particular, for $z^s=1$ one can take $\omega=z$ and recover a known pure state of mean entanglement $e$ in addition to $\Phi_s$.

\subsection{Reaching the rate without an initial loan}\label{totalshort}

The protocol above also gives a uniform bound on the total loss over any number of copies. We first compute the loss conditional on the fifth pair. Given its index and the measurement record, $X_5,Y_5$ have equal posterior probability. Write $\eta$ for the resulting main output, $d=|z-\omega|$, and $h_2$ for the binary entropy. Equation~\eqref{overlapphase} gives the two eigenvalues of the mixture in its two-vector span, with a zero appended if necessary. Alice's marginal is $(\id_3+MM^\dagger)/6$. Thus
\[
 \lambda(\eta)=\left(\frac{1\pm\sqrt{1-5d^2/36}}2\right),\qquad
 \lambda(\eta_A)=\frac13(1,1+d/4,1-d/4),
\]
where zero eigenvalues outside the span are omitted. Using the same hashing direction $S(A)-S(AB)$ throughout, the conditional deficit is
\begin{equation}\label{fdef}
 f(d)=\log_2 3-S(\eta_A)+S(\eta)
 =h_2\!\left(\frac{1-\sqrt{1-5d^2/36}}2\right)
  +\frac23\left[1-h_2\!\left(\frac12+\frac d8\right)\right].
\end{equation}
This function is nondecreasing on $[0,2]$ and tends to zero at zero. For a fixed block of $n$ inputs and a loan of $\Phi_s$, use the same nearest $s$th root $\omega$ on each input. The recovered auxiliary is a tensor factor on every branch. Keeping the record on both sides gives
\begin{equation}\label{supfixed}
 ne-\frac{2n}{27}f(|z-\omega|)\le
 Q(\rho_z^{\otimes n}\otimes[\Phi_s])-\log_2 s\le ne .
\end{equation}
The upper bound follows from Lemma~\ref{losslemma} applied to the product ensemble. The upper bound holds for any pure auxiliary when its own entanglement replaces $\log_2 s$. Since $|z-\omega|\le\pi/s$, the supremum of the net yield over pure auxiliaries is $ne$.

\para{Reusing the exact outputs}
For unassisted operation start at $s=1$. Whenever the recovered main output is known to be $\Phi_r$ with $r=2$ or $3$, combine it with $\Phi_s$ to obtain $\Phi_{sr}$ for the next round. This happens with probability $25/27$. On the fifth pair, keep $\eta$ separately and reuse $\Phi_s$ unchanged. At each round choose a nearest $s$th root of unity to $z$. Given the complete record, the final state is the tensor product of the saved fifth-pair outputs and the last auxiliary. Its entanglement contribution $\log_2 s$ counts every exact output once. The coherent information for the chosen direction adds on these tensor factors and averages over the shared record. Hence the expected sum of $f(d)$ over fifth-pair outcomes bounds $ne-Q_n(\rho_z)$ from above.

After $j$ increases, $s\ge2^j$. The expected number of fifth-pair outcomes before the next increase is $2/25$, or less upon truncation. The remaining inputs are independent of the earlier record. We obtain
\begin{equation}\label{growth}
 0\le ne-Q_n(\rho_z)\le\frac2{25}\sum_{j\ge0}
 f\big(\min\{|z-1|,\pi 2^{-j}\}\big).
\end{equation}
The series converges since $f(d)=O(d^2\log(1/d))$ near zero. Dividing by $n$, taking the limit, and using the ensemble upper bound gives $e\le\ED(\rho_z)\le\EC(\rho_z)\le\EF(\rho_z)\le e$. This proves Eq.~\eqref{commonrate} for the whole family. The auxiliary in this argument comes entirely from the given inputs.

\para{An explicit bound for $z_\star$}
For $j=0,1$ the candidate root $1$ gives $d\le2/\sqrt5$. For $j=2$ the only possible ranks are $4,6,9$. Use the candidate $\mathrm i$ for $s=4$ and $d\le\pi/6$ for the other two. Thus $d\le\sqrt{2/5}$. Equation~\eqref{fdef} gives $f(2/\sqrt5)<0.212$ and $f(\sqrt{2/5})<0.119$. These bounds can be checked by reducing the logarithm arguments to $1\le x\le2$ with powers of two and expanding $\ln x$ in $t=(x-1)/(x+1)$. After the first 18 terms $2t^{2l+1}/(2l+1)$, $0\le l<18$, the remainder is at most $2t^{37}/[37(1-t^2)]$.

For $j\ge3$ put $u=4^{-j}$. Then $d^2\le10u$ and $\sqrt{1-5d^2/36}>0.98$. Rationalizing the first argument of $h_2$ in Eq.~\eqref{fdef} bounds it by $0.36u$. Since $h_2(x)\le x\log_2(\mathrm e/x)$, the first term is at most $0.36u(2j+3)$. For the second term, integrate the second derivative twice to obtain
\[
 1-h_2((1+y)/2)\le\frac{y^2}{2\ln 2\,(1-y^2)}
 \qquad(0\le y<1).
\]
Taking $y=d/4$ bounds the second term by $0.31u$. Combining these estimates yields
\begin{equation}\label{smallconstant}
 ne-Q_n(\rho_\star)\le\frac2{25}
 \left[0.543+\sum_{j\ge3}\frac{0.36(2j+3)+0.31}{4^j}\right]
 =\frac{14927}{300000}<0.05 .
\end{equation}
This bounds the loss of coherent information before hashing. It does not bound the error of a one-shot conversion to a prescribed number of Bell pairs.

\subsection{The obstruction for an arbitrary fixed pure auxiliary}\label{stopproof}

\begin{lemma}[Multiplicity condition]\label{phaselemma}
Let $\chi$ be a fixed finite-dimensional pure state. If $\ell(\mathcal E_z\otimes\chi)=0$, every distinct positive Schmidt probability of $\chi$ has a multiplicity $m$ satisfying $z^m=1$.
\end{lemma}
\begin{proof}
Restrict to the positive Schmidt supports of $\chi$. In Schmidt coordinates let $s$ be its rank and $\Lambda>0$ its diagonal matrix of Schmidt probabilities. Take a sequence of finite protocol trees with $L+J\to0$. Their depths need not be bounded. We use a first-crossing argument as in asymptotic local discrimination~\cite{Klein}. Here different inputs may merge into the same output, and the auxiliary spectrum may be nonuniform.

\para{A reference probability on the tree}
Use independent maximally mixed local inputs on the spaces of dimensions $11s,34s$ to define a reference distribution $\nu$ on paths. At any node normalize the two cumulative local Kraus effects to traces $11s$ and $34s$, respectively, and denote them by $F,G$. Omit nodes of zero reference probability. At each step only one effect changes. For instance, if Alice acts, the unnormalized child effects sum to her parent effect and their trace ratios are the reference transition probabilities. Consequently $F,G$ and every real bilinear function of $F,G$ are bounded martingales under $\nu$. At the root $F=\id_{11s}$ and $G=\id_{34s}$ on the respective input spaces. The normalized effects take values in a compact set independent of the number of rounds.

For component $i$ let $F_i=A_i^\dagger F A_i$, $G_i=B_i^\dagger G B_i$, with the frames tensored with $\id_s$. Set $d_i=r_i s$, $f_i=\Tr F_i/d_i$, $g_i=\Tr G_i/d_i$. Let $a_i$ be the probability of the node given component $i$, divided by its reference probability. Up to local isometries, the coefficient matrix of its filtered vector is
\[
 \sqrt{F_i}D_i(\sqrt{G_i})^{\mathsf T},\qquad
 D_i=\frac{\id_{r_i}\otimes\sqrt{\Lambda}}{\sqrt{r_i}} .
\]
Its squared Hilbert--Schmidt norm is $a_i$. Write $\lambda$ for the descending spectrum of $D_i^2$ and $\lambda'_t$ for the conditional output Schmidt probabilities at leaf $t$, sorted and padded to $d_i$ entries. Taking absolute determinants squared gives
\begin{equation}\label{detloss}
 b_i=(\det F_i\det G_i)^{1/d_i}
 =a_i\left(\frac{\prod_j\lambda'_{t,j}}{\prod_j\lambda_j}\right)^{1/d_i}
 \le f_i g_i .
\end{equation}
At $a_i=0$ the matrix product vanishes and $b_i=0$. The inequality follows by comparing geometric and arithmetic means on each side.

\para{Preservation of the Schmidt spectra}
For fixed $i$, denote expectation under the actual distribution given $i$ by $\mathbb E_i$ and the corresponding mean entanglement loss by $L_i$. All $L_i$ tend to zero because they are nonnegative and each input has positive probability. At each local measurement the other party's reduced state is unchanged on average. Convexity of the sum of its largest $k$ eigenvalues for every $k$ gives $\lambda\prec\mathbb E_i\lambda'_t$. Since $\log_2\lambda$ is decreasing, summation by parts gives
\[
 \mathbb E_i D(\lambda'_t\Vert\lambda)
 =L_i+\langle\lambda-\mathbb E_i\lambda'_t,\log_2\lambda\rangle
 \le L_i .
\]
Pinsker's inequality implies convergence in mean $\ell^1$ distance. For this fixed positive input spectrum the ratio raised to the power $1/d_i$ in Eq.~\eqref{detloss} is bounded and continuous. Changing measure gives $\mathbb E_\nu b_i\to1$ at the leaves. Since $f_i g_i$ is a martingale of initial value one, $\mathbb E_\nu(f_i g_i-b_i)\to0$.

\para{Bilinear constraints on terminal effects}
Let $a=\sum_i a_i/27$ and let $\omega$ be the normalized state obtained by filtering $\rho_z\otimes[\chi]$ with $\sqrt F\otimes\sqrt G$. Define
\[
 C(F,G)=\sum_i(f_i g_i-b_i)+aS(\omega).
\]
The last term is extended by zero at $a=0$ since the rank is at most 27. This nonnegative continuous function has terminal expectation tending to zero. Indeed, the two cumulative Kraus operators differ from the square roots only by scalar factors and output isometries, so $\mathbb E_\nu aS(\omega)=J$.

At $C=0$, equality in Eq.~\eqref{detloss} implies
\begin{equation}\label{scalarleaf}
 g_i(F_i-f_i\id)=0,\qquad f_i(G_i-g_i\id)=0 .
\end{equation}
If $f_i g_i>0$, both restrictions are scalar multiples of isometries at the level of the Kraus operators. The component survives with its original Schmidt probabilities. Otherwise one of the two frames is annihilated. All surviving vectors are collinear since their mixture is pure.

For a pair $X_j,Y_j$ write $M=A_X^\dagger F A_{Y_j}$ and $N=B_{X_j}^\dagger G B_{Y_j}$, temporarily suppressing $j$. If both survive, their normalized local image frames have the same ranges on the respective sides, by equality of the supports of their reduced states. Thus $M,N$ are positive multiples of unitaries $U_0,V_0$. Collinearity gives $U_0D_i V_0^{\mathsf T}=e^{\mathrm i\theta}D_i$ with $r_i=3$. Multiplying by the adjoint shows that $U_0$ commutes with $D_i$, so $V_0=e^{\mathrm i\theta}\bar U_0$. If one component is annihilated, positivity makes $M$ or $N$ zero. In both cases
\begin{equation}\label{crossleaf}
 M\otimes\bar N-\bar N\otimes M=0,\qquad
 MN^{\mathsf T}-\frac{\Tr(MN^{\mathsf T})}{3s}\id=0,\qquad
 [M,\id_3\otimes\Lambda]\otimes\bar N=0 .
\end{equation}
The last bracket denotes the commutator. If both matrices are nonzero, the first identity makes $M$ proportional to $\bar N$. The second then makes $MM^\dagger$ a positive scalar matrix.

\para{Stopping before a component can be lost}
Let $R$ sum the Frobenius norms of all left sides in Eqs.~\eqref{scalarleaf} and~\eqref{crossleaf}. On the compact effect space $C=0$ implies $R=0$. Hence $\mathbb E_{\rm leaf}R\to0$ under $\nu$, by bounding $R$ on $C\le\epsilon$ by its supremum there and using $\Pr(C>\epsilon)\le\mathbb E C/\epsilon$ on the complement.

Stop the first time any $f_i$ or $g_i$ is at most $1/2$, or at the leaf if no such crossing occurs. Before taking norms the residuals are real bilinear in $F,G$, so conditional Jensen gives $\mathbb E_{\rm stop}R\le\mathbb E_{\rm leaf}R$. Keep a flag recording which party crossed first or that there was no crossing. Pass to a weakly convergent subsequence of the stopped reference distributions including the flags. In the limit Eqs.~\eqref{scalarleaf} and~\eqref{crossleaf} hold almost surely, and $\mathbb E_{\rm stop}F=\id$, $\mathbb E_{\rm stop}G=\id$. For the no-crossing flag, $C=0$ also holds because these nodes are leaves. All components would survive with unchanged Schmidt rank, which is impossible for collinear vectors of ranks $2s$ and $3s$. The no-crossing flag thus has zero limiting probability. In either remaining case the unchanged party has all weights at least $1/2$ by closedness.

\para{Only Bob can cross first}
If Alice crosses first, all $F_i$ are scalar by Eq.~\eqref{scalarleaf}. The common coordinate $a$ and the coordinates $q_1,p_1$ in $L_+,L_-$ tie all these scalars to a common $c$. Nine coordinate diagonal blocks of $F$, all except $h,w$, equal $c\id_s$. By the columns $(\ell_1+h)/\sqrt2$ and $(\ell_1+w)/\sqrt2$, the triangle inequality bounds the operator norm of $\sqrt F$ restricted to either exceptional coordinate by $(1+\sqrt2)\sqrt c$. Hence
\[
 11s=\Tr F\le[9+2(1+\sqrt2)^2]cs,\qquad c\ge 11/(15+4\sqrt2)>1/2 ,
\]
contrary to a crossing.

Thus Bob crosses first almost surely, and all $G_i$ are scalar. Along each path adjacent edges share a vertex. The $L_\pm$ tie the two paths of a given sign, so the diagonal blocks at their vertices are $g_\pm\id_s$. The $T_1,\ldots,T_4$ force $g_{X_j}=p$ for all $j$, and $T_0$ forces $g_{Y_1}=p$. Compressing to $d_j^\pm$ yields
\[
 g_++g_-=p+g_{Y_j},\qquad
 G_{x_{j0},y_{j0}}+G_{x_{j0},y_{j0}}^\dagger=(g_+-g_-)\id_s .
\]
Using $j=1$ first gives $g_{Y_j}=p$ for all $j$. Since $34s=\Tr G=(30p+2g_++2g_-)s$, we get $p=1$. A crossing requires $g_+\ne g_-$, so every $N_j$ is nonzero. All the rank-three compressions on Alice's side now equal $c\id_{3s}$ for the same $c\ge1/2$, by Eq.~\eqref{scalarleaf} and their common first column. The first diagonal block of $M_j$ is $c\id_s$ and all other blocks in its first row and column vanish. Equation~\eqref{crossleaf} therefore makes $M_j/c$ unitary and commuting with $\id_3\otimes\Lambda$.

\para{Recovering the phase}
At such a stopped point put $D_b=\sqrt F(\ket b\otimes\id_s)/\sqrt c$ and write $D_1,D_2$ for $D_{\ell_1},D_{\ell_2}$. Each rank-three frame is carried isometrically into the same space because the matrix of overlaps $M_j/c$ is unitary. The columns for $Y_1,Y_2$ give $D_u=D_1U$ and $D_v=D_1V$ for unitaries $U,V$ commuting with $\Lambda$. The columns for $Y_3$ imply $D_h=D_1B+D_2C'$ for some matrices $B,C'$. Orthogonality to $D_1U-D_2$ gives $C'=U^\dagger(\id+B)$. Normalizing the column $(D_1+D_h)/\sqrt2$ gives $(\id+B)^\dagger(\id+B)=\id$. Consequently $F_{hh}=c(\id+B^\dagger B)$.

Here we use the entire stopped distribution. Since $\mathbb E F_{hh}=\id_s=\mathbb E F_{aa}=\mathbb E(c\id_s)$, positivity forces $B=0$ almost surely. Hence $D_h=D_2U^\dagger$. The same argument using $Y_4$ gives $D_w=D_2V^\dagger$. Finally the two columns of $Y_5$ are orthogonal only if $U^\dagger V=zVU^\dagger$, or $VU=zUV$. Restriction to each eigenspace of $\Lambda$ and taking determinants yields $z^m=1$ for its dimension $m$.
\end{proof}

This proof allows the number of rounds to grow along the approximating sequence. A protocol terminating almost surely can also be truncated. On the unfinished branches the extra loss is bounded by their total probability times $\log_2(3s)+\log_2 27$, since a conditional pure vector has Schmidt rank at most $3s$ and a posterior mixture has rank at most 27. Fixed-dimensional limits of LOCC output channels are covered by continuity of the coherent information.

\subsection{All fixed block lengths and all pure catalysts}\label{allblocks}

\begin{prop}[Criterion for a fixed auxiliary]\label{exactaux}
For each $n\ge1$ and each finite-dimensional pure state $\chi$, the following statements are equivalent.
\begin{enumerate}[label=(\roman*)]
\item $Q(\rho_z^{\otimes n}\otimes[\chi])-E(\chi)=ne$.
\item For every multiplicity $m$ of a distinct positive Schmidt probability of $\chi$, $z^m=1$.
\item An LOCC protocol on $\rho_z^{\otimes n}\otimes[\chi]$ returns $\chi$ exactly on every branch and leaves an independent pure state known to both parties, with mean entanglement $ne$.
\end{enumerate}
\end{prop}
\begin{proof}
By Lemma~\ref{losslemma}, (i) implies $\ell(\mathcal E_z^{\otimes n}\otimes\chi)=0$. Fix a string $y$ of the last $n-1$ component labels and let $\psi_y$ be their normalized product vector. Condition on this string only in the analysis. The pure-state loss is linear under grouping by strings. The mean residual entropy is at least the grouped average by concavity. Since the conditional losses are nonnegative, taking the infimum gives
\begin{equation}\label{suffix}
 \ell(\mathcal E_z^{\otimes n}\otimes\chi)
 \ \ge\ 27^{1-n}\ell(\mathcal E_z\otimes\psi_y\otimes\chi).
\end{equation}
For a string entirely of rank-two components the auxiliary $\psi_y\otimes\chi$ has multiplicities $2^{n-1}m$. For a rank-three string the multiplicities are $3^{n-1}m$. Both are allowed, so Lemma~\ref{phaselemma} gives $z^{2^{n-1}m}=z^{3^{n-1}m}=1$. These powers of 2 and 3 are relatively prime, proving (ii).

Under (ii), $z$ has finite order $q$ dividing every $m$. Grouping equal Schmidt probabilities into sets of $q$ gives $\chi=\Phi_q\otimes\chi'$ up to local changes of basis. Take $\omega=z$ and use $\Phi_q$ successively on the $n$ inputs as in Sec.~\ref{seed}. This proves (iii). Copying the record to both parties gives coherent information $ne+E(\chi)$, equal to the ensemble upper bound, proving (i).
\end{proof}

The least possible Schmidt rank and entropy are therefore $q$ and $\log_2q$ when the phase has finite order $q$. For $z=1$ the protocol needs no loan. For $z=-1$ the catalyst must contain a Bell pair as a tensor factor, and that pair alone suffices. For a phase of infinite order no fixed finite-dimensional pure catalyst works. The finite-order and infinite-order cases are both dense on this continuous curve of states of equal rank and rate.

\begin{proof}[Completion of the proof of Theorem~\ref{unbounded}]
If $z_\star$ were a root of unity, $z_\star+z_\star^{-1}=6/5$ would be a rational algebraic integer, which is impossible. Proposition~\ref{exactaux} and the ensemble upper bound give the strict inequality~\eqref{netblock}, including a product auxiliary. Equation~\eqref{supfixed} gives the supremum over auxiliaries. Section~\ref{totalshort} proves reversibility without assistance, and Eq.~\eqref{smallconstant} gives the upper bound in Eq.~\eqref{strictblock}.
\end{proof}

\section{A four-copy bound in arbitrary dimensions}\label{basic}
\subsection{Rates and comparison operators}
With $\Gamma$ denoting partial transposition on all of Bob's systems in fixed bases, let
\begin{equation}\label{rdef}
 R_n(\rho)=\min_{X\ge0,\ \|X^\Gamma\|_1\le1}D(\rho^{\otimes n}\Vert X)
\end{equation}
be the Rains bound on $n$ copies~\cite{Rains,WD}. Here $D(\omega\Vert X)=\Tr\omega(\log_2\omega-\log_2 X)$ is infinite unless $\supp\omega\subseteq\supp X$. The constraint allows $\Tr X<1$. We write $\|M\|_1=\Tr\sqrt{M^\dagger M}$ and denote the largest singular value by $\|M\|_\infty$.  Write $\EP$ for the distillation rate under PPT channels, i.e., quantum channels $\Lambda$ for which $\Gamma_{\rm out}\circ\Lambda\circ\Gamma_{\rm in}$ is completely positive.

The inequalities
\begin{equation}\label{chain}
 \ED\le\EP\le R_n/n\le R_1\le\EF,\qquad n\ge1 ,
\end{equation}
hold without any additivity hypothesis on EOF. The Rains converse~\cite{Rains,EW} follows by testing the output of a PPT protocol against the target maximally entangled projector $\Phi_K$ of Schmidt rank $K$. A feasible $X$ in Eq.~\eqref{rdef} has trace at most one and remains feasible under the protocol, by trace-norm contraction on Hermitian operators after conjugation by partial transpose. Its output has overlap at most $1/K$ with $\Phi_K$ since $\|\Phi_K^\Gamma\|_\infty=1/K$. If the true output overlap is $F$, data processing under this binary test gives
\[
 R_N\ge F\log_2 K-h_2(F)
\]
for a protocol on $N$ copies. Feasible operators are closed under tensor products. Thus $R_N\le aR_n+bR_1$ for $N=an+b$ and $0\le b<n$. Divide by $N$ and take $F\to1$ to obtain $\EP\le R_n/n$. Here $h_2$ is the binary entropy in bits.

For a finite ensemble $\rho=\sum_\alpha p_\alpha[\psi_\alpha]$ of average entanglement $\eav$, expand the product ensemble as $\Omega=\rho^{\otimes n}=\sum_i w_i[\xi_i]$, omitting zero weights. Decompose each $\xi_i=\sum_j r_{ij}g_{ij}$ in any Schmidt basis across $A^n|B^n$, with positive amplitudes and matched product vectors $g_{ij}$. Set $\sigma_i=\sum_j r_{ij}^2[g_{ij}]$ and $\sigma=\sum_i w_i\sigma_i$. These comparison states are separable. Joint convexity and additivity of pure-state entropy give
\begin{equation}\label{joint}
 R_n\le D(\Omega\Vert\sigma)\le \sum_i w_iD([\xi_i]\Vert\sigma_i)=n\eav .
\end{equation}
Taking an optimal ensemble at $n=1$ proves the last inequality of Eq.~\eqref{chain}. If $R_n=n\EF$, every optimal ensemble gives equality throughout Eq.~\eqref{joint}, for every independent choice of Schmidt bases. Joint convexity also holds for unnormalized positive comparison operators, as seen in the variational proof of Lemma~\ref{supportlemma}. A common rescaling by $1/N$ adds $\log_2 N$ to the relative entropy.

\subsection{A perturbation of six product labels}
Choose two distinct labels with weights $p,q>0$ and write
\begin{equation}\label{pairs}
 \psi=\sum_i r_i g_i,\quad g_i=\ket{a_i b_i},\qquad
 \phi=\sum_k s_k h_k,\quad h_k=\ket{c_k d_k}.
\end{equation}
All Schmidt amplitudes are positive. Write $U_{ik}=\ov{a_i}{c_k}$ and $V_{ik}=\ov{b_i}{d_k}$ for the local overlap matrices. We test their entrywise moduli without assuming either marginal has full rank.

\begin{lemma}[Four-copy overlap]\label{four}
If $R_4=4\EF$, then for any two positive-weight components of an optimal ensemble and any choice of Schmidt bases, $A_0=B_0$ for all $i,j,k,l$, where
\[
 A_0=|U_{ik}V_{jl}|^2,\qquad B_0=|U_{jl}V_{ik}|^2 .
\]
\end{lemma}
\begin{proof}
The identity is immediate if $i=j$ and $k=l$. Otherwise, set $w=p^2q^2$ and $\lambda=(r_i r_j s_k s_l)^2$. In product Schmidt bases the dephased comparison state for the word $\psi\psi\phi\phi$ has the same diagonal entry $\lambda$ at the two orthogonal vectors
\[
 a=g_i g_j h_k h_l,\qquad b=g_j g_i h_l h_k .
\]
Add $t(\dy ab+\dy ba)$ with $0<t<\lambda$. The two eigenvalues become $\lambda\pm t$. The word has squared overlaps $2\lambda,0$ with the symmetric and antisymmetric combinations, so the relative entropy decreases by $2\lambda\ln(1+t/\lambda)$ in natural units.

Interchange copies 1 and 3 to perturb a second word. Write $e_{ij}=\ket{a_i\bar b_j}$ and $f_{kl}=\ket{c_k\bar d_l}$, with complex conjugation in Bob's fixed basis. After partial transpose and division by $t$, the first perturbation is $K=\dy uv+\dy vu$, where
\[
 u=e_{ij}e_{ji}f_{kl}f_{lk},\qquad v=e_{ji}e_{ij}f_{lk}f_{kl}.
\]
The second, $K'$, uses the permuted vectors $u',v'$. Copy 2 if $i\ne j$, or copy 4 if $k\ne l$, ensures that $\sps\{u,u'\}\perp\sps\{v,v'\}$. Furthermore $\ov u{u'}=A_0$ and $\ov v{v'}=B_0$. The identity
\[
 \dy uv+\dy{u'}{v'}=
 \tfrac12\big(\dy{u+u'}{v+v'}+\dy{u-u'}{v-v'}\big)
\]
splits the off-diagonal block into two terms with mutually orthogonal left and right vectors. Thus
\[
 \|K+K'\|_1=\tau:=2\big(\sqrt{(1+A_0)(1+B_0)}+\sqrt{(1-A_0)(1-B_0)}\big).
\]
This formula also covers vanishing difference vectors.

Index the six words by the two positions occupied by $\psi$. Pair them as $(12,23)$, $(13,14)$ and $(24,34)$. Each pair is obtained by a common permutation of the two words in the construction above. All six weights are $w$. The original mixture has partial-transpose trace norm one, so the triangle inequality bounds the perturbed norm by $1+3wt\tau$. Divide the mixture by this number. Applying Eq.~\eqref{joint} with the modified comparison operators gives
\begin{equation}\label{fourvar}
 (\ln 2)(4\eav-R_4)\ge
 12w\lambda\ln(1+t/\lambda)-\ln(1+3wt\tau).
\end{equation}
For an optimal ensemble the left side vanishes at $R_4=4\EF$. The right side is zero at $t=0$ and has right derivative $3w(4-\tau)$ there. By Cauchy--Schwarz, $\tau\le4$, with equality only if $A_0=B_0$. A positive derivative would contradict Eq.~\eqref{fourvar} for sufficiently small $t>0$, proving the claim.
\end{proof}

\section{Structure of an optimal ensemble}\label{rigidity}

\subsection{What equality preserves when a label is discarded}
The second inequality in Eq.~\eqref{joint} is data processing under erasure of a classical label. Equality implies recoverability~\cite{Petz,recovery}. We give a direct argument that keeps track of the Schmidt amplitudes. It supplies both a support identity for the two-copy test and a phase constraint for the four-copy test.

\begin{lemma}[Support and Schmidt amplitudes]\label{supportlemma}
Suppose $R_n=n\EF$ and use an optimal ensemble in Eq.~\eqref{joint}. For $P$ the projection onto $\supp\Omega$, every $i,j$ satisfies
\begin{equation}\label{support}
 P\ket{g_{ij}}=[\xi_i]\ket{g_{ij}} .
\end{equation}
For two single-copy components as in Eq.~\eqref{pairs}, put $z=\ov\psi\phi$. Then for every $h>0$,
\begin{equation}\label{residues}
 \sum_{k:s_k=h} U_{ik}V_{ik}=z\,\mathbf{1}_{\{r_i=h\}} .
\end{equation}
Both identities hold for every choice of Schmidt bases, including rotations within degenerate subspaces.
\end{lemma}
\begin{proof}
For $M,N\ge0$ with $\Tr M=1$ and $\supp M\subseteq\supp N$, fix $t>0$ and define
\[
 F_t(M,N)=\max_X\{2\operatorname{Re}\Tr X^\dagger M
                 -\Tr X^\dagger NX-t\Tr M X^\dagger X\}.
\]
The maximum is over all complex matrices on the same space. In eigenbases $u_\mu$ of $N$ and $v_\lambda$ of $M$, completing squares gives the optimality equation and value
\[
 NX+tXM=M,\qquad
 F_t(M,N)=\sum_{\lambda>0,\,\mu\ge0}
 \frac{\lambda^2|\ov{u_\mu}{v_\lambda}|^2}{\mu+t\lambda}.
\]
The sum counts multiplicities. Terms with $\mu=0$ vanish by the support condition. Choose the maximizer with zero columns on $\ker M$. Integration term by term gives
\[
 (\ln2)D(M\Vert N)
 =\int_0^\infty \left(F_t(M,N)-\frac{1}{1+t}\right)\,\dd t .
\]
For each $t$ the function $F_t$ is jointly convex, being a supremum of linear functions. Its convexity gap in Eq.~\eqref{joint} is continuous and nonnegative for $t>0$. Since the integral vanishes, this gap vanishes for every $t$. A maximizer $X_t$ for $(\Omega,\sigma)$ must therefore maximize each positive-weight term $([\xi_i],\sigma_i)$.

Applying the optimality equation to these terms gives
\begin{equation}\label{xt}
 X_t\ket{\xi_i}=\sum_j\frac{r_{ij}}{r_{ij}^2+t}\ket{g_{ij}},
 \qquad \bra{g_{ij}}X_t=\frac{r_{ij}}{r_{ij}^2+t}\bra{\xi_i}.
\end{equation}
For the second identity, multiply the equation on the right by $\id-[\xi_i]$ to see that the row vanishes on $\xi_i^\perp$. For the mixture, $t X_t\ket{v_\lambda}=t\lambda(\sigma+t\lambda\id)^{-1}\ket{v_\lambda}$ for each eigenvector of $\Omega$ with $\lambda>0$. Thus $tX_t\to P$ by the choice on the kernel. Taking the limit in the second identity proves Eq.~\eqref{support}.

By Eq.~\eqref{chain}, $R_1=\EF$. Repeat the argument at one copy and compute $\bra{g_i}X_t\ket\phi$ using both identities in Eq.~\eqref{xt}. This gives
\[
 \sum_k\frac{s_k U_{ik}V_{ik}}{s_k^2+t}=\frac{r_i z}{r_i^2+t}.
\]
The two rational functions agree for every $t>0$. Comparing residues at $-h^2$ and dividing by $h$ proves Eq.~\eqref{residues}.
\end{proof}

\subsection{A necessary condition on every pair}
\begin{theorem}[Pairwise structure]\label{pairthm}
If $R_4=4\EF$, every two components $\psi,\phi$ of positive weight in any optimal ensemble obey the following rule.
\begin{enumerate}[label=(\roman*)]
\item If $\ov{\psi}{\phi}=0$, their local supports are orthogonal on at least one side.
\item Otherwise, after local isometries the components have the form
\begin{equation}\label{flagpair}
 \psi=\eta\otimes\ket{\alpha\beta},\qquad
 \phi=\eta\otimes\ket{\alpha'\beta'} ,
\end{equation}
where $\eta$ is a common bipartite pure state and the remaining factors are local pure states. The isometries may depend on the pair.
\end{enumerate}
\end{theorem}
\begin{proof}
For identical rays the result is immediate. If $U=0$ or $V=0$, the components are locally orthogonal. Otherwise Lemma~\ref{four} implies $|V_{ik}|=c|U_{ik}|$ for all entries, including zeros, with $c=\|V\|_{\rm F}/\|U\|_{\rm F}>0$. The Frobenius norms are unchanged by rotations of the Schmidt bases.

Fix a row $i$ and a group of columns with $s_k=h$. Denote the two row segments by $u,v$. An arbitrary unitary on these columns on Alice's side, paired with its complex conjugate on Bob's side, leaves $\phi$ unchanged. Applying the modulus identity in every such basis gives
\[
 |v\bar x|=c|ux|\qquad\text{for every unit column vector }x .
\]
Equality of the associated rank-one quadratic forms gives $v=\zeta\bar u$ with $|\zeta|=c$ if $u\ne0$, and $v=0$ otherwise. Thus
\[
 \left|\sum_{k:s_k=h}U_{ik}V_{ik}\right|
       =c\sum_{k:s_k=h}|U_{ik}|^2 .
\]
There can be no cancellation within an equal-amplitude block. Equation~\eqref{residues} now forces $z\ne0$ and makes every block with $r_i\ne h$ vanish. In the matching block the same equation fixes the phase, giving $V=c(z/|z|)\bar U$ and squared row norm $|z|/c$ for $U$.

Rotate the Schmidt bases of $\psi$ within each equal-amplitude block. Every new row of $U$ has the same norm. Polarization within each block, and disjoint support across blocks, imply $UU^\dagger=(|z|/c)\id$. Interchanging the components gives $U^\dagger U=(|z|/c)\id$. The amplitudes and their multiplicities agree, and $U=aW$, $V=b\bar W$ for a block unitary $W$, with $a=\sqrt{|z|/c}$ and $b=z/a$. Rotate the bases of $\phi$ once more to obtain
\begin{equation}\label{overlaps}
 U=a\id,\quad V=b\id,\qquad 0<a\le1,\quad 0<|b|\le1,\quad ab=z .
\end{equation}
The two Alice frames have the same Gram matrix as $\{\ket i\ket\alpha\}_i$ and $\{\ket i\ket{\alpha'}\}_i$ with $\ov\alpha{\alpha'}=a$. The same holds on Bob's side with overlap $b$. Equal Gram matrices define isometries on the spans, even when the matrices are singular. Extend them by enlarging the output spaces if necessary to obtain Eq.~\eqref{flagpair}.
\end{proof}

Let $P_\psi,Q_\psi$ project onto the supports of the two reductions of $\psi$. Both cases of Theorem~\ref{pairthm} give the same projection formula, by local orthogonality or Eq.~\eqref{overlaps}. By linearity,
\begin{equation}\label{filter}
 (P_\psi\otimes Q_\psi)\ket v=\ov\psi v\ket\psi
 \qquad(v\in\supp\rho).
\end{equation}
The two local tests therefore isolate $\psi$. To recover the entire EOF one must also account for the entanglement in all other branches.

\begingroup\revisioncolor
\subsection{What three copies already imply}\label{tripletest}

We show that $R_3=3\EF$ suffices for Eq.~\eqref{filter} in any dimensions. It also suffices for all of Theorem~\ref{pairthm} when Alice has dimension three. The distinction concerns orthogonal pairs of entangled vectors.

\para{A finite-copy optimality condition}
If $R_n=n\EF$, subadditivity and Eq.~\eqref{chain} imply $R_j=j\EF$ for $1\le j\le n$. At each such length use the product of a fixed optimal ensemble, as in Eq.~\eqref{joint}. For a word $x$ of probability $w_x>0$ write its vector as $\sum_i t_i g_i$, where $g_i=\ket{a_i b_i}$ are matched Schmidt vectors and $t_i>0$. Suppress $x$ on these vectors and amplitudes. Define
\[
 f(y)=y/\sinh y,\quad f(0)=1,\qquad
 F_x=\sum_{i,j} f(\ln(t_i/t_j))\dy{g_i}{g_j}.
\]
There is one Hermitian contraction $H$ for this length with $X=H^\Gamma\ge F_x$ for every word. Indeed, for arbitrary $T_x\ge0$ with $\|(\sum_xT_x)^\Gamma\|_1\le1$, replace the comparison operator $\sigma_x$ by $(1-s)\sigma_x+sT_x/w_x$ in Eq.~\eqref{joint}. The average remains feasible. At $s=0$ the upper bound is tight, so its right derivative in natural units is nonnegative. \proofedit{We use only the calculation of the logarithm derivative at a fixed $\sigma_x$} in the proof of Lemma~\ref{commonmatrix}. \proofedit{This calculation allows singular $\sigma_x$ and does not require $R_j=j\EF$ for all $j$.} It gives $1-\sum_x\Tr F_xT_x\ge0$. Dualizing yields the asserted $H$. Explicitly, write $(\sum_x T_x)^\Gamma=Y_+-Y_-$ with $Y_\pm\ge0$ and $\Tr(Y_++Y_-)\le1$. The dual minimizes $\lambda$ under $-\lambda\id\le H\le\lambda\id$ and $H^\Gamma\ge F_x$. Small positive definite $T_x$ with a small common positive addition to both parts give strict feasibility.

Put $e_{ij}=\ket{a_i\bar b_j}$. Since $1=\bra{g_i}F_x\ket{g_i}\le\bra{e_{ii}}H\ket{e_{ii}}\le1$, positivity of $X-F_x$ gives
\[
 Xg_i=F_xg_i,\qquad
 t_i=t_j\quad\Longrightarrow\quad He_{ij}=e_{ji}.
\]
Indeed $\bra{e_{ji}}H\ket{e_{ij}}=\bra{g_j}X\ket{g_i}=1$ in the second case. A contraction preserves inner products between vectors on which it preserves norms, since $\id-H^\dagger H$ annihilates each of them.

\para{Alignment and projection}
Use the two components of Eq.~\eqref{pairs}, writing $f_{kl}=\ket{c_k\bar d_l}$. At three copies, compare the action of $H$ on
\[
 e_{ij}e_{ji}f_{kk}\longmapsto e_{ji}e_{ij}f_{kk},\qquad
 f_{kk}e_{ji}e_{ij}\longmapsto f_{kk}e_{ij}e_{ji}.
\]
The input and output inner products agree, so $|U_{ik}V_{jk}|=|U_{jk}V_{ik}|$. Exchanging the components gives the row version. In any row $i$ in which both matrices are nonzero we thus have $|V_{ik}|=\alpha_i|U_{ik}|$ for every $k$, with $\alpha_i>0$ the ratio of the row norms. It is invariant under the paired column rotations in the proof of Theorem~\ref{pairthm}. The same quadratic-form argument, now with $\alpha_i$, gives
\[
 \left|\sum_{k:s_k=h}U_{ik}V_{ik}\right|
       =\alpha_i\sum_{k:s_k=h}|U_{ik}|^2 .
\]

If $z=\ov\psi\phi\ne0$, Eq.~\eqref{residues} makes every row nonzero in both matrices. Only matching amplitudes $r_i=s_k$ can contribute, and $V_{ik}=\alpha_i(z/|z|)\bar U_{ik}$. For two rows $i,j$, choose $U_{ik},U_{jl}\ne0$. At two copies the contraction takes $e_{ij}e_{ji}$ to $e_{ji}e_{ij}$ and $f_{kl}e_{ji}$ to $f_{lk}e_{ij}$, since $s_k r_j=s_l r_i$. Preservation of their inner product gives
\[
 U_{ik}\bar V_{jl}=U_{jl}\bar V_{ik}.
\]
Thus $\alpha_i=\alpha_j$. The common ratio is invariant under all paired basis changes, and the polarization argument of Theorem~\ref{pairthm} gives Eq.~\eqref{overlaps}.

If $z=0$, Eq.~\eqref{residues} instead forbids a row nonzero in both matrices. Exchanging the components shows that the nonzero columns are also disjoint. Hence $\sum_k s_k U_{ik}V_{jk}=0$ for every $i,j$. This proves Eq.~\eqref{filter} by linearity in both cases. If one component is a product, disjointness of the nonzero rows or columns already forces $U=0$ or $V=0$.

\para{The remaining orthogonal pairs}
Suppose $z=0$ and $U,V$ are both nonzero. If both components have Schmidt rank two, each matrix has exactly one nonzero entry and the two entries occupy different rows and columns. We claim that the two Alice supports have zero intersection. Otherwise $\|U\|_\infty=1$. Relabel indices and adjust phases so $c_0=a_0$ in the notation of Eq.~\eqref{pairs}, with $U_{00}=1$, $V_{11}\ne0$ and $V_{00}=0$. Use the two-copy certificate and separate the two parties by a comma. Acting with $X$ on a matched vector of $\phi\psi$ gives
\[
 M=\bra{c_1 a_0,b_1 b_0}X\ket{c_0 a_1,d_0 b_1}
   = f\bigl(\ln(s_1r_0/(s_0r_1))\bigr)V_{11}\ne0 .
\]
But partial transposition and the equal-amplitude swap on $\psi\psi$ give
\[
 M=\bra{c_1 a_0,\bar d_0\bar b_1}H\ket{a_0 a_1,\bar b_1\bar b_0}
   =\ov{c_1 a_0,\bar d_0\bar b_1}{a_1 a_0,\bar b_0\bar b_1}=0 ,
\]
a contradiction. In dimension three two rank-two supports must intersect. If either component has Schmidt rank three on a qutrit, every column or every row of $U$ is nonzero, forcing $V=0$. This proves the full pairwise rule for a qutrit.

\subsection{Generic supports at every mixed-state rank}\label{genericsupport}

Fix local dimensions $a,b$, put $D=ab$, and draw an $m$-plane $S$ from the unitarily invariant probability measure on the complex Grassmannian, $2\le m\le D$. With probability one, \emph{every} entangled state with support exactly $S$ satisfies $R_3/3<\EF$. The exceptional set depends only on the subspace, not on the nonzero eigenvalues or the choice of eigenbasis within it.

Indeed, if an entangled state with this support satisfies $R_3=3\EF$, an optimal ensemble contains an entangled ray $\psi$ of Schmidt rank $s\ge2$. Write $L_\psi=\ran P_\psi\otimes\ran Q_\psi$. By Sec.~\ref{tripletest}, Eq.~\eqref{filter} requires
\[
 S=\mathbb C\psi\oplus W,\qquad W\subset L_\psi^\perp,\quad \dim W=m-1 .
\]
This is impossible if $m-1>D-s^2$. Otherwise choosing the two local $s$-planes and a full-rank coefficient matrix up to scale costs $2[s(a+b-s)-1]$ real parameters. The choices of $W$ form a Grassmannian of real dimension $2(m-1)(D-s^2-m+1)$. These fibers vary smoothly on the fixed-Schmidt-rank stratum. The real dimension of the parameter space falls short of $2m(D-m)$ by
\[
 2\big[(a-s)(b-s)+(m-1)(s^2-2)\big]>0 .
\]
The smooth map to $S$ therefore has measure-zero image. The union over $s$ is finite. \genericedit{Reversibility forces $R_3=3\EF$ by Theorem~\ref{bridge} and Eq.~\eqref{chain}. Adding $m^2-1$ parameters for a full-rank state on $S$ to both counts proves the measure-zero claim of Theorem~\ref{expcriterion} for reversible entangled states.} No claim is made that separable states have measure zero. The exponential consequence is proved in Sec.~\ref{exp}.
\par\endgroup

\section{A qutrit and a finite-dimensional partner}\label{qutrit}

Suppose Alice has three levels. Two entangled pure states must then use at least one common direction on her side. This intersection determines which information Bob can recover without disturbing either state.

\begin{theorem}[Qutrit--qudit criterion]\label{qutritthm}
For every $3\times d$ state the following are equivalent.
\begin{enumerate}[label=(\roman*)]
\item $\ED=\EC$ (equivalently, $\ED=\EF$).
\item $\EP=\EF$.
\item \revised{$R_3=3\EF$.}
\item There are normalized entangled pure states $\eta_j$ of weights $w_j>0$ and a possibly subnormalized separable operator $\sep\ge0$ such that
\begin{equation}\label{normal}
 \rho=\sum_j w_j[\eta_j]+\sep,\qquad
 Q_jQ_k=0\ (j\ne k),\qquad (P_j\otimes Q_j)\sep=0\quad\text{for all }j ,
\end{equation}
where $P_j=P_{\eta_j}$, $Q_j=Q_{\eta_j}$. An empty sum is allowed.
\end{enumerate}
In this case $\ED=\EP=\EC=\EF=\sum_j w_j E(\eta_j)$.
\end{theorem}
\begin{proof}
Theorem~\ref{bridge} and Eq.~\eqref{chain} give (i)$\Rightarrow$(ii)$\Rightarrow$(iii). Suppose (iii) holds and fix an optimal ensemble. For any two entangled components, Alice's support dimensions are at least two, so the supports intersect. \revised{By Sec.~\ref{tripletest}, (iii) implies the pairwise rule of Theorem~\ref{pairthm} on a qutrit. Orthogonal components therefore have orthogonal supports on Bob's side.} Otherwise the common direction gives $\|U\|_\infty=1$. Hence $a=1$ in Eq.~\eqref{overlaps}, and the components have identical Schmidt vectors on Alice's side in the aligned bases, with the same amplitudes.

Group entangled components by their Alice marginal $D_A$. Different groups have orthogonal Bob supports. Within a group, Eq.~\eqref{overlaps} with $a=1$ gives
\begin{equation}\label{sesqui}
 \Tr_B\dy{\psi_\alpha}{\psi_\beta}
    =\ov{\psi_\beta}{\psi_\alpha}D_A .
\end{equation}
For orthogonal components both sides vanish. This identity is independent of the pairwise basis choices.

By sesquilinearity Eq.~\eqref{sesqui} holds for any two vectors in the span of the group. Diagonalize the weighted mixture of each group separately. Each normalized eigenvector of positive weight still has marginal $D_A$ and is entangled. Distinct orthogonal eigenvectors have zero cross partial trace, including within degenerate eigenspaces. For coefficient matrices $M_u,M_v$ in fixed product bases, $\Tr_B\dy uv=M_u M_v^\dagger$. Its vanishing is exactly orthogonality of the two Bob supports. This constructs a single ensemble with the required mutually orthogonal $Q_j$.

A product component cannot share the Schmidt rank of an entangled component. \revised{By the same three-copy rule it is orthogonal to each entangled component on at least one side.} For a fixed group, if its Alice vector is not orthogonal to $\supp D_A$, its Bob vector is orthogonal to the Bob support of the entire group. This property survives diagonalization. Collecting all product components yields the last condition in Eq.~\eqref{normal}.

Conversely, Bob measures the projections $Q_j$ and their complementary projection. Upon receiving outcome $j$, Alice tests $P_j$ and announces success or failure. Success gives $\eta_j$ with unconditional probability $w_j$. On $N$ copies the parties can concentrate each successful class separately~\cite{BBPS}. For any fixed $\epsilon>0$, the probability of obtaining fewer than $\lfloor N(w_j-\epsilon)\rfloor$ copies in any class with $w_j>\epsilon$ tends to zero. Letting $\epsilon$ tend to zero gives a yield of $\sum_j w_j E(\eta_j)$. Decomposing $\sep$ into product states gives the same upper bound on $\EF$. Equations~\eqref{chain} and $\ED\le\EC\le\EF$ prove the claim.
\end{proof}

\revised{In higher dimensions the same recovery argument works under $R_4=4\EF$ if some optimal ensemble has pairwise intersecting Alice supports for its entangled components, for instance when each has Schmidt rank greater than $d_A/2$. Here we use Theorem~\ref{pairthm} at four copies. The reduction to three copies above also uses the low Schmidt ranks on a qutrit.}

\subsection{When two-way communication is necessary}\label{directions}

Two-way communication can improve distillation even for two qubits~\cite{BDSW}. Reversibility changes the minimum dimension. If Alice holds a qubit, every entangled component in Eq.~\eqref{normal} has $P_j=\id_A$. Bob can therefore identify the entangled sectors and announce their labels. Concentrating each class of pure states requires no message from Alice~\cite{BBPS}. Thus communication from Bob to Alice suffices for every reversible $2\times d$ state.

\para{Two qutrits}
Let $r=\ED=\EC$ and let $x=\ED^{\to}$ and $y=\ED^{\leftarrow}$ be the rates with messages only from Alice to Bob and only from Bob to Alice, respectively. We show that $r-\max\{x,y\}\le1/3$ with equality in the example of Eq.~\eqref{qutritrates}. For pure or separable states, $x=y=r$.

For a reversible entangled mixed state, Eq.~\eqref{normal} has only one entangled component, since two subspaces of dimension at least two in Bob's qutrit cannot be orthogonal. This component $\psi$ has Schmidt rank two, since rank three leaves no room for noise. Write $\rho=p[\psi]+\sigma$, with $p<1$, and let $P,Q$ be the local support projections of $\psi$. Then $r=pE(\psi)\le p$ and $(P\otimes Q)\sigma=0$. Set
\[
 a=\Tr[(P\otimes Q^\perp)\sigma],\qquad b=\Tr[(P^\perp\otimes Q)\sigma],\qquad a+b\le1-p .
\]
Alice measures $P$ and announces success with probability $p+a$. The unnormalized successful branch is $p[\psi]+a\alpha\otimes Q^\perp$ for a state $\alpha$ supported on $P$, since $Q^\perp$ has rank one. Zero-weight terms are omitted. The two terms have orthogonal supports on Bob's side, so the entropy of mixing cancels in the coherent information. Hashing the successful copies~\cite{DW} gives $x\ge r-aS(\alpha)\ge r-a$. Exchanging the parties gives $y\ge r-bS(\beta)\ge r-b$, where $\beta$ is the corresponding state on $Q$. Hence
\[
 r-\max\{x,y\}\le\min\{r,a,b\}\le\min\{r,(1-r)/2\}\le 1/3 .
\]

\para{Attainability}
Let $\Phi=[\Phi^+]$ with $\ket{\Phi^+}=(\ket{00}+\ket{11})/\sqrt2$, let $\pi_2$ be the maximally mixed state on levels $0,1$, and let $f=[2]$ denote the erasure flag. The state giving Eq.~\eqref{qutritrates} is
\[
 \rho_{AB}=\tfrac13\big(\Phi_{AB}+\pi_{2,A}\otimes f_B+f_A\otimes\pi_{2,B}\big).
\]
Comparing flags recovers a Bell pair with probability $1/3$. The other two terms are separable, so preparation costs at most $1/3$ ebit per copy. Thus $r=1/3$. The state has a symmetric extension to two receivers,
\[
 \omega_{ABB'}=\tfrac13\big(\Phi_{AB}\otimes f_{B'}+\Phi_{AB'}\otimes f_B+
 f_A\otimes\pi_{2,B}\otimes\pi_{2,B'}\big).
\]
Tracing out either receiver gives the same marginal $\rho_{AB}$ up to relabeling. The extension persists under tensor powers. Both receivers could apply the same decoder to Alice's messages, so one-way distillation at a positive rate would produce a pair arbitrarily close to a Bell state between Alice and each receiver, contradicting monogamy~\cite{NHextend}. Thus $x=0$, and symmetry under exchange of the parties gives $y=0$.

\section{Reversibility and a two-copy criterion for a qubit}\label{results}
For $d_A=2$ every entangled component has $P_j=\id_A$. Thus the \revised{three-copy} argument of Sec.~\ref{qutrit} places the separable remainder entirely outside the entangled supports on Bob's side. We now show that two copies already force this stronger separation.

\begin{theorem}[Two-copy criterion]\label{main}
For every $2\times d$ state the following conditions are equivalent.
\begin{enumerate}[label=\textup{(\roman*)}]
\item $\ED=\EF$.
\item $\EP=\EF$.
\item $R_2=2\EF$.
\item Bob's space has an orthogonal decomposition $B=B_0\oplus B_1\oplus\cdots\oplus B_m$ such that
\begin{equation}\label{blocks}
 \rho=p_0\sigma_0\oplus\bigoplus_{j=1}^m p_j[\eta_j],
\end{equation}
where $\sigma_0$ is separable on $A\otimes B_0$ and each $\eta_j$ is an entangled pure state whose support on Bob's side is the two-dimensional space $B_j$.
\end{enumerate}
The weights are nonnegative and sum to one. Zero-weight terms may be omitted, and $m=0$ is allowed. Under any of these conditions,
\begin{equation}\label{rate}
 \ED=\EP=\EC=\EF=\sum_{j=1}^m p_j S(\Tr_B[\eta_j]).
\end{equation}
\end{theorem}

\begin{corollary}[LOCC reversibility]\label{rev}
A qubit--qudit state satisfies $\ED=\EC$ if and only if it admits the decomposition~\eqref{blocks}. For every state without this decomposition,
\begin{equation}\label{strict}
 \ED\le\EP\le R_2/2<\EC.
\end{equation}
\end{corollary}
\begin{proof}
The equivalence follows from Theorems~\ref{bridge} and~\ref{main}. For the stronger endpoint $R_2/2<\EC$, combine $R_2/2<\EF$ with $\EC=\EF$ from Theorem~1.1(3) of Ref.~\cite{Goel}.
\end{proof}
Only the last comparison in Eq.~\eqref{strict} invokes the qubit cost identity. Preparation is by LOCC even when distillation is allowed to use PPT channels.

\subsection{An erasure flag and its loss}
The smallest reversible mixed entangled examples occur for $d=3$. Up to local unitaries, all reversible mixed entangled states of a qubit and a qutrit take the form
\begin{equation}\label{erase}
 \rho=p[\psi_b]+(1-p)\sigma_A\otimes[2],\qquad
 \ket{\psi_b}=\sqrt b\ket{00}+\sqrt{1-b}\ket{11},
\end{equation}
where $0<p,b<1$ and $\sigma_A$ is arbitrary. Indeed, the single entangled block uses two of Bob's three levels. The rate is $p h_2(b)$, where $h_2$ is the binary entropy. For $d=2$ the entangled block exhausts Bob's space, so every mixed entangled two-qubit state is irreversible.

For $b=1/2$ and $\sigma_A=\id_2/2$, Eq.~\eqref{erase} describes the erasure experiment at the beginning of the Letter. Suppose Bob replaces the flag by a maximally mixed qubit and keeps no record of doing so. The resulting state is $p[\psi_{1/2}]+(1-p)\id_4/4$. Its partial transpose has smallest eigenvalue $(1-3p)/4$. For $1/3<p<1$ it remains entangled, but reversibility is lost. The flag allowed the parties to separate the intact Bell pairs from noise without measuring either qubit of an intact pair.

More generally, $m$ entangled blocks imply $\rk\rho\le m+2(d-2m)=2d-3m$. The upper bound $2d-3$ for reversible entangled states is attained by one entangled block and a maximally mixed remainder when $d>2$, and by a pure entangled state when $d=2$. Sec.~\ref{test} gives a way to test the block structure directly from the density matrix.

\subsection{Proof of the two-copy criterion}\label{proof}
Equation~\eqref{chain} gives (i)$\Rightarrow$(ii)$\Rightarrow$(iii).
For (iv)$\Rightarrow$(i), Bob measures the blocks of Eq.~\eqref{blocks} and tells Alice the outcomes. They discard the separable block and apply pure-state concentration separately to each remaining class~\cite{BBPS}. This achieves the sum in Eq.~\eqref{rate}. Resolving $\sigma_0$ into pure product states gives the same upper bound on $\EF$. Together with $\ED\le\EC\le\EF$ this proves Eq.~\eqref{rate}. Communication from Bob to Alice alone suffices for this recovery.

For (iii)$\Rightarrow$(iv), assume $R_2=2\EF$. Fix a finite optimal ensemble in Eq.~\eqref{ef} with strictly positive weights. By subadditivity and Eq.~\eqref{chain}, $R_1=\EF$. Lemma~\ref{supportlemma} applies to both one and two copies. We first constrain the projection of one component onto the Bob support of another. Two perturbations will then remove the remaining freedom.

Fix an entangled component $\psi=r_0 g_0+r_1 g_1$, where $g_i=\ket{a_i b_i}$ and $r_i>0$, and any other component $\phi$. With $z=\ov{\psi}{\phi}$, the one-copy identity gives
\begin{equation}\label{matrix}
 M_{ij}=\ov{a_i b_j}{\phi},\qquad
 M=\begin{pmatrix}r_0z&x\\y&r_1z\end{pmatrix}.
\end{equation}
For $\psi^{\otimes2}$ the Schmidt coefficients of $01$ and $10$ are both $r_0r_1$. A simultaneous real Hadamard rotation on Alice's and Bob's Schmidt bases makes
\[
 g_+=\tfrac12(\ket{a_0a_1}+\ket{a_1a_0})\otimes
                 (\ket{b_0b_1}+\ket{b_1b_0})
\]
a matched product vector across $A^2|B^2$. Taking its overlap with $\phi^{\otimes2}$ and applying Eq.~\eqref{support} yields
\begin{equation}\label{xy}
 r_0r_1 z^2+xy=\ov{g_+}{\phi^{\otimes2}}=r_0r_1z^2,\qquad xy=0 .
\end{equation}
The product $xy$ is complex, with no conjugation. We still have to rule out a single nonzero off-diagonal entry.

\subsection{A two-copy perturbation}
\begingroup
\setlength{\abovedisplayskip}{6pt plus 1pt minus 1pt}
\setlength{\belowdisplayskip}{6pt plus 1pt minus 1pt}
Let $p,q$ be the weights of $\psi,\phi$. Write $\phi=\sum_k s_k\ket{c_k d_k}$ in Schmidt form with $s_k>0$. Set
\begin{equation}\label{XY}
 e_{ij}=\ket{a_i\bar b_j},\qquad f_k=\ket{c_k\bar d_k},\qquad
 X_k=\ov{e_{01}}{f_k},\quad Y_k=\ov{e_{10}}{f_k}.
\end{equation}
Bars denote conjugation in Bob's fixed basis. We order factors by copy across $A^2|B^2$.

\begin{lemma}[Two-copy overlap]\label{wedgelemma}
If $R_2=2\EF$, then for all $k,l$
\begin{equation}\label{wedge}
 X_kY_l=Y_kX_l .
\end{equation}
\end{lemma}
\begin{proof}
In the product Schmidt bases of Eq.~\eqref{joint}, perturb only the $\psi\psi$ comparison state by
\[
 t\left(\dy{g_0g_1}{g_1g_0}+\hc\right),\qquad 0<t<\lambda=r_0^2r_1^2 .
\]
The eigenvalues become $\lambda\pm t$ on the symmetric and antisymmetric combinations, with squared overlaps $2\lambda$ and $0$ with $\psi\psi$. After mixing, the partial transpose is
\begin{equation}\label{signed}
 A+u([m_+]-[m_-]),\qquad
 m_\pm=(e_{01}e_{10}\pm e_{10}e_{01})/\sqrt2,
 \quad A=\sigma^\Gamma,\quad u=p^2t.
\end{equation}
Put $a=q^2s_k^2s_l^2$ and $\beta=|\ov{m_-}{f_k f_l}|^2=\tfrac12|X_kY_l-Y_kX_l|^2$. For $k=l$ Eq.~\eqref{wedge} is automatic. For $k\ne l$ the $\phi\phi$ label contributes two orthogonal vectors of equal weight $a$. Hence
\[
 A\ge a([f_k f_l]+[f_l f_k])\ge a[f_-],\qquad
 f_-=(f_k f_l-f_l f_k)/\sqrt2 .
\]
Antisymmetry gives $|\ov{m_-}{f_-}|^2=2\beta$. Combining $a[f_-]$ with $-u[m_-]$ yields
\begin{align}
 \|A+u([m_+]-[m_-])\|_1
 &\le 1-a+u+\|a[f_-]-u[m_-]\|_1 \notag\\
 &=1-a+u+\sqrt{(a+u)^2-8au\beta}=:N(t).
 \label{trace}
\end{align}
The square root follows by diagonalizing on the span of $f_-,m_-$. Dividing the perturbed operator by $N(t)$ makes it feasible. The symmetric eigenvalue increases from $\lambda$ to $\lambda+t$ in the label of weight $p^2$. Joint convexity then gives
\begin{equation}\label{gain}
 (\ln2)(2\EF-R_2)\ge
 2p^2\lambda\ln(1+t/\lambda)-\ln N(t)=4p^2t\beta+O(t^2).
\end{equation}
Thus $R_2=2\EF$ forces $\beta=0$, proving Eq.~\eqref{wedge}.
\end{proof}
\endgroup

\subsection{The remaining case and the singular logarithm}\label{singular}
We now use the fact that Alice holds a qubit. Recall that $U_{ik}=\ov{a_i}{c_k}$ and $V_{ik}=\ov{b_i}{d_k}$. Since $a_0,a_1$ span Alice's space, the two-row isometry $U$ has either one or two columns. Applying opposite phases to the two vectors in each Schmidt pair leaves the corresponding state unchanged. We can make the first column of $U$ real and nonnegative. A second column, if present, is a phase times a real vector orthogonal to the first. Removing that phase makes $U$ real even when some entries vanish. Use Eqs.~\eqref{xy} and \eqref{wedge} in this convention. Then
\begin{equation}\label{realU}
 X_k=U_{0k}\overline{V_{1k}},\qquad
 Y_k=U_{1k}\overline{V_{0k}},\qquad
 x=\sum_k s_k\overline{X_k},\qquad y=\sum_k s_k\overline{Y_k}.
\end{equation}

If one off-diagonal entry is nonzero, exchange $0,1$ if necessary so that $x\ne0$ and $y=0$. Then $X\ne0$, and Eqs.~\eqref{wedge} and \eqref{realU} force $Y=0$. Suppose first that every $U_{1k}$ is nonzero. All $V_{0k}$ must vanish, so $M_{00}=0$ and $z=0$. Applying Lemma~\ref{supportlemma} in the reverse direction to the Schmidt vectors of $\phi$ gives
\[
 0=s_k z=\ov{\psi}{c_kd_k}
   =r_0 U_{0k}V_{0k}+r_1 U_{1k}V_{1k}.
\]
It follows that all $V_{1k}$ vanish, contradicting $X\ne0$.

Consequently some $U_{1k}=0$. The vector $c_k$ is then parallel to $a_0$, and the other column, if present, has vanishing first entry. As $x\ne0$, this particular $k$ satisfies $\ov{b_1}{d_k}\ne0$. The next lemma excludes exactly this case, including when $\phi$ is a product state.

\begin{lemma}[An aligned Schmidt vector]\label{aligned}
Let $\psi$ be as in Eq.~\eqref{matrix}. If the Schmidt dephasing of another component in the optimal ensemble contains the projector $[a_0 d']$ with positive weight and $|\ov{b_1}{d'}|>0$, then $R_1<\EF$.
\end{lemma}
\begin{proof}
Adjust the phase of $d'$ so that $\alpha=\ov{b_1}{d'}>0$, without changing the projector. Put $v=\ket{a_1d'}$, $D_0=r_0^2[g_0]+r_1^2[g_1]$ and $Y=\dy{g_0}{v}+\dy{v}{g_0}$. The one-copy comparison state $\sigma$ contains $p D_0$ from $\psi$ and $b[a_0 d']$ from the other label, with $b>0$ including the label probability. Fix $C>\max\{r_0^{-2},p/b\}$. For $t>0$ replace $D_0$ by $D_t$, producing the mixture $Z_t$ given by
\begin{equation}\label{dt}
 D_t=D_0+tY+Ct^2\id,\qquad Z_t=\sigma+p(tY+Ct^2\id).
\end{equation}
Completing the square yields
$r_0^2[g_0]+tY+(t^2/r_0^2)[v]\ge0$ and hence $D_t>0$. Under partial transpose, $Y^\Gamma=\dy{a_0\bar d'}{a_1\bar b_0}+\hc$. Since $\sigma^\Gamma\ge b[a_0\bar d']$, the same square completion gives $Z_t^\Gamma\ge0$. Therefore $Z_t/\Tr Z_t$ is feasible and its normalization costs only $\ln(1+2dpCt^2)$ in natural logarithms.

The issue is whether the new eigenvalues near zero can offset a linear gain in the original support. Let $P$ project onto $\operatorname{span}\{g_0,g_1\}$, set $A_t=PD_tP|_{\ran P}$ and $B=PY(\id-P)$. For $s\ge0$ the Schur complement gives, on $\ran P$,
\begin{equation}\label{schur}
 P(D_t+s\id)^{-1}P=\left(A_t+s\id-\frac{t^2 BB^\dagger}{s+Ct^2}\right)^{-1}.
\end{equation}
Because $BB^\dagger\le[g_0]$ and $C>r_0^{-2}$, both $A_t+s\id$ and the matrix inverted on the right are bounded below by $(m+s)\id$ for some $m>0$ independent of all sufficiently small $t$ and all $s\ge0$. Indeed the subtracted term is at most $[g_0]/C$, while $A_t$ tends to $D_0|_{\ran P}$.

The integral representation $\ln x=\int_0^\infty[(1+s)^{-1}-(x+s)^{-1}]\,\dd s$ and the resolvent identity now yield
\begin{equation}\label{logestimate}
 \|P\ln D_t P-\ln A_t\|_\infty
 \le \int_0^\infty \frac{t^2\|B\|_\infty^2\,\dd s}{(s+Ct^2)(m+s)^2}
 =O(t^2|\ln t|).
\end{equation}
Splitting the integral at $s=1$ proves the last estimate. We can thus differentiate the logarithm on the positive two-dimensional block alone. There $PYP=\alpha(\dy{g_0}{g_1}+\hc)$. The off-diagonal divided difference of the logarithm gives, with $\de=(\ln2)D$,
\begin{align}
 \de([\psi]\Vert D_t)-\de([\psi]\Vert D_0)
  &=-2\alpha\gamma t+O(t^2|\ln t|),\label{derivative}\\
 \gamma&=r_0r_1\int_0^\infty\frac{\dd s}{(r_0^2+s)(r_1^2+s)}
 =r_0r_1\frac{\ln r_0^2-\ln r_1^2}{r_0^2-r_1^2}>0 .\label{gamma}
\end{align}
The continuous value is $\gamma=1$ when $r_0=r_1$. Joint convexity, valid also for unnormalized positive comparison operators, gives
\[
 \de(\rho\Vert Z_t/\Tr Z_t)
 \le (\ln2)\EF-2p\alpha\gamma t+O(t^2|\ln t|).
\]
For sufficiently small positive $t$ this is strictly below $(\ln2)\EF$.
\end{proof}

Lemma~\ref{aligned} contradicts $R_1=\EF$. Thus both $x$ and $y$ vanish. Although phases were chosen separately for each pair of components, the resulting statement is independent of those choices. With $Q_\psi$ the projection onto the Bob support of $\psi$, we have
\begin{equation}\label{projection}
 (\id_A\otimes Q_\psi)\ket\phi=\ov\psi\phi\ket\psi
\end{equation}
for every entangled component $\psi$ and every component $\phi$ of the optimal ensemble. This recovers the qubit form of Eq.~\eqref{filter} under the weaker hypothesis $R_2=2\EF$.

\begin{proof}[Completion of the proof of Theorem~\ref{main}]
For a product $\phi$ the left side of Eq.~\eqref{projection} has Schmidt rank at most one. It must therefore vanish. All product components can be combined into a separable part supported on Bob's side orthogonally to every entangled component.

For two entangled components use Eq.~\eqref{projection} in both directions. Moving the Bob projection across the partial trace yields
\begin{equation}\label{cross}
 \Tr_B\dy\phi\psi=\ov\psi\phi\,\rho_A^\psi
                  =\ov\psi\phi\,\rho_A^\phi,\qquad \rho_A^\psi=\Tr_B[\psi].
\end{equation}
If their Alice marginals differ, the cross partial trace vanishes. In a common basis on Alice, its entries are all pairwise inner products between the two sets of Bob row vectors. Its vanishing is therefore equivalent to orthogonality of the two Bob supports.

Group the components as in the proof of Theorem~\ref{qutritthm}. Equation~\eqref{cross} gives precisely Eq.~\eqref{sesqui} within each group. Spectral decomposition therefore produces mutually orthogonal two-dimensional supports on Bob's side, proving Eq.~\eqref{blocks}.
\end{proof}

This last change of ensemble matters. For instance, a Bell pair tensored with a local mixture of two nonorthogonal states on Bob's side is reversible. The original local labels need not be distinguishable. Diagonalizing the mixture provides the distinguishable labels that the theorem guarantees.

\subsection{Why one copy can miss the loss}\label{separation}

Wang and Duan~\cite{WD} proved that the Rains bound can be nonadditive. Here the question is whether its value per copy can decrease even when the one-copy bound equals the full formation cost. This also differs from asking when PPT distillation attains a Rains bound~\cite{Lami,Barber}.

\begin{theorem}[One-copy equality is insufficient]\label{counter}
For each $d\ge4$ there is a rank-two state on $2\times d$ such that
\begin{equation}\label{example}
 R_2/2<R_1=\EF=h_2(1/10001).
\end{equation}
Thus two is the smallest uniform block length for a criterion of the form $R_n/n=\EF$ on qubit--qudit states.
\end{theorem}
\begin{proof}
We first construct the state for $d=4$. Use real orthonormal bases $a_0,a_1$ and $b_0,\ldots,b_3$. Set $u=4/5$, $v=3/5$, $\mu=1/5$ and
\[
 c_0=u a_0+v a_1,\qquad c_1=-v a_0+u a_1,\qquad
 d_i=\mu b_i+\sqrt{1-\mu^2}\,b_{i+2}\quad(i=0,1).
\]
With $g_i=\ket{a_i b_i}$, $h_i=\ket{c_i d_i}$ and $(r_0,r_1)=(100,1)/\sqrt{10001}$, put
\begin{equation}\label{frames}
 \begin{aligned}
 \psi&=r_0g_0+r_1g_1,&\phi&=r_0h_0+r_1h_1,\\
 \rho&=\tfrac12([\psi]+[\phi]),&
 \sigma&=\tfrac12\sum_{i=0}^1r_i^2([g_i]+[h_i]).
 \end{aligned}
\end{equation}
The two frames overlap according to $\ov{g_i}{h_j}=u\mu\,\delta_{ij}$. In particular $|\ov\psi\phi|=u\mu<1$. On the four-dimensional support $S$ of $\sigma$ we may identify $g_i$ with $\ket i\ket e$ and $h_i$ with $\ket i\ket f$ for unit vectors satisfying $\ov e f=u\mu$. In these coordinates
\[
 \rho=[r]\otimes\tau,\qquad
 \sigma=\diag(r_0^2,r_1^2)\otimes\tau,\qquad
 \tau=\tfrac12([e]+[f]),
\]
where $\ket r=r_0\ket0+r_1\ket1$. Thus $D(\rho\Vert\sigma)=h_2(r_1^2)$. We use these coordinates only for the logarithm. Partial transpose always refers to the physical cut.

\para{A sufficient optimality condition}
Let $P$ project onto $S$. Let $L$ be the gradient of $X\mapsto\Tr\rho\ln X$ at $\sigma$ within $S$, extended by zero on $S^\perp$. Diagonalizing $\tau$, each positive eigenvalue cancels from the logarithmic derivative in its two-dimensional block. Equation~\eqref{gamma} gives
\[
 L|_S=\begin{pmatrix}1&\gamma\\\gamma&1\end{pmatrix}\otimes\id_2,\qquad
 \gamma=\frac{200\ln100}{9999}<\tfrac1{10},\qquad \Tr L\sigma=1.
\]
Compression of the operator-concave logarithm and the tangent inequality on $S$ imply
\begin{equation}\label{tangent}
 \Tr\rho\ln X\le\Tr\rho\ln(PXP|_S)
       \le\Tr\rho\ln\sigma+\Tr LX-1 .
\end{equation}
For singular $X$, apply both inequalities to $X+\epsilon\id$ before taking $\epsilon\downarrow0$. It suffices to find a Hermitian $H$ with
\begin{equation}\label{dual}
 \|H\|_\infty\le1,\qquad H^\Gamma\ge L.
\end{equation}
Indeed, for feasible $X$, $\Tr LX\le\Tr HX^\Gamma\le1$. This proves $R_1\ge D(\rho\Vert\sigma)$, while Eq.~\eqref{frames} gives $\EF\le h_2(r_1^2)$.

\para{Construction of the certificate}
Let $T$ have columns $g_0,g_1,h_0,h_1$ followed in order by
\[
 \ket{a_0b_1},\quad\ket{c_0d_1},\quad\ket{a_1b_0},\quad\ket{c_1d_0}.
\]
After reordering, these form two orthonormal frames with cross Gram matrix equal to $\mu$ times an orthogonal matrix. The eigenvalues of $T^\dagger T$ are $1\pm\mu$, each fourfold. Define a linear map $W$ annihilating the first four columns and taking the last four to real vectors $w,w',z,z'$ with Gram matrix
\[
 G=\begin{pmatrix}q\id_2&-\gamma J\\-\gamma J&q\id_2\end{pmatrix},
 \qquad J=\begin{pmatrix}1&\mu/u\\\mu/u&1\end{pmatrix},\qquad q=1/6 .
\]
Such vectors exist since $\gamma\|J\|_\infty<1/8<q$. Define
\[
 Q=W^\dagger W=(T^{-1})^\dagger(0_4\oplus G)T^{-1},\qquad H=\id-Q .
\]
Then $\Tr Q\le 4q/(1-\mu)=5/6$, so $\|H\|_\infty\le1$. Also
$\|Q^\Gamma\|_\infty\le\|Q^\Gamma\|_2=\|Q\|_2\le\Tr Q<1$,
where $\|\cdot\|_2$ is the Hilbert--Schmidt norm. Hence $H^\Gamma>0$.

It remains to check the action on all of $S$, including matrix elements into $S^\perp$. For real vectors $s,t$,
\[
 \bra{s t}Q^\Gamma\ket{a_i b_i}
 =\langle W(s\otimes b_i),W(a_i\otimes t)\rangle ,
\]
and the same formula holds in the other frame. With $s=a_i$ the entry is zero because $Wg_i=0$, and likewise for $s=c_i$ and input $h_i$. For the complementary Alice directions the Gram matrix gives
\[
\begin{array}{ccrrrr}
 \toprule
 \text{Input}&s & t=b_0&t=b_1&t=d_0&t=d_1\\
 \midrule
 g_0&a_1&0&-\gamma&0&-\mu\gamma\\
 g_1&a_0&-\gamma&0&-\mu\gamma&0\\
 h_0&c_1&0&-\mu\gamma&0&-\gamma\\
 h_1&c_0&-\mu\gamma&0&-\gamma&0\\
 \bottomrule
\end{array}
\]
For example, the last entry in the first row is $\langle z,uw'\rangle=-\mu\gamma$. Since $b_0,b_1,d_0,d_1$ span Bob's space, $Q^\Gamma g_i=-\gamma g_{1-i}$ and $Q^\Gamma h_i=-\gamma h_{1-i}$. Thus $H^\Gamma$ leaves $S$ invariant and agrees with $L$ there. Positivity on $S^\perp$ proves Eq.~\eqref{dual}.

\para{Strict decrease}
The ensemble in Eq.~\eqref{frames} is now known to be optimal. It has $xy=-v^2\mu^2r_0r_1\ne0$ in Eq.~\eqref{matrix}, contradicting Eq.~\eqref{xy} if $R_2=2\EF$. This proves Eq.~\eqref{example}. An isometric embedding on Bob's side and extension of $H$ by the identity on the extra dimensions give the same certificate for every $d>4$.
\end{proof}

\subsection{Recognizing the blocks from a density matrix}\label{test}

The criterion in Eq.~\eqref{blocks} can be checked without finding an EOF-optimal ensemble. Write $\rho=\sum_{i,j=0}^1\dy i j\otimes B_{ij}$ in any basis on Alice's side. Bob's projective measurement preserves $\rho$ on average precisely when its projections commute with all four matrices $B_{ij}$. Solve the real linear system
\begin{equation}\label{commutant}
 X=X^\dagger,\qquad XB_{ij}=B_{ij}X\quad(0\le i,j\le1).
\end{equation}
If a nonscalar solution exists, split Bob's space into its distinct eigenspaces and repeat with the restricted matrices on each of them. Dimensions strictly decrease at each split. Call the final subspaces irreducible, and ignore blocks of zero weight when inspecting the state.

\begin{prop}\label{recognition}
For any choices in the splitting procedure, Eq.~\eqref{blocks} holds exactly when every nonzero final block is either separable or a rank-one entangled operator. If the input is known to be entangled and $d\le5$, linear algebra and partial transposition suffice.
\end{prop}
\begin{proof}
If all blocks pass, take the direct sum of the separable blocks. An entangled rank-one block has a two-dimensional Bob support. Any extra dimension in its subspace could be split off, contradicting irreducibility. Conversely, given Eq.~\eqref{blocks}, further splitting the separable sector preserves separability. In each entangled sector the two Bob row vectors $v_0,v_1$ of the pure state are linearly independent. The four operators $\dy{v_i}{v_j}$ span the full matrix algebra there, so the sector is irreducible.

To compare two final decompositions, take a projection $Q$ from one and a projection $P$ from the other with $PQ\ne0$. Such a $P$ always exists. The map $T=PQ:\ran Q\to\ran P$ intertwines the two restrictions of each $B_{ij}$. Since $B_{ij}^\dagger=B_{ji}$, both $T^\dagger T$ and $TT^\dagger$ commute with the respective restricted families. They are positive scalar multiples of the identities, with equal scalar. Thus $T$ is proportional to a unitary, and the blocks differ only by a unitary on Bob's side.

For a known entangled input at least one rank-one entangled block is necessary. If one exists it occupies two dimensions, leaving at most three for $d\le5$. On $2\times2$ and $2\times3$, positivity of the partial transpose is equivalent to separability~\cite{PPT}. This suffices to check all remaining blocks after identifying the rank-one entangled ones.
\end{proof}

For larger $d$ the procedure still applies, but testing separability of the remainder can be a separate problem. Without any promise on the input, purely separable states also pass, including those with no rank-one blocks.

\section{Small rank and small kernel in arbitrary dimensions}\label{ranks}
Theorem~\ref{pairthm} constrains pairs of vectors. When the state has rank two, a single pair spans its support. When the kernel is small, each entangled component consumes a definite number of independent directions in that kernel. These two arguments place no restriction on either local dimension.

\subsection{Rank at most two}\label{ranksec}
\begin{theorem}[Low rank]\label{lowrank}
Suppose $\rk\rho\le2$. Then $\ED=\EC$, $\ED=\EF$, $\EP=\EF$ and $R_4=4\EF$ are equivalent. They hold exactly when at least one of the following conditions is satisfied.
\begin{enumerate}[label=(\roman*)]
\item $\rho=p[\psi]+(1-p)[\phi]$ with $0<p<1$, where $P_\psi P_\phi=0$ or $Q_\psi Q_\phi=0$.
\item Under local isometries, $\rho=[\eta]\otimes\tau_{\rm sep}$ for a fixed bipartite pure state $\eta$ and a separable state $\tau_{\rm sep}$ of the additional local systems. The vector $\eta$ may be a product vector.
\end{enumerate}
The common value of $\ED,\EP,\EC,\EF$ is $pE(\psi)+(1-p)E(\phi)$ in (i) and $E(\eta)$ in (ii).
\end{theorem}
\begin{proof}
It suffices by Theorem~\ref{bridge} and Eq.~\eqref{chain} to assume $R_4=4\EF$ for necessity and to prove $\ED=\EF$ for sufficiency. A pure state satisfies (ii). At rank two take a finite optimal ensemble and combine repeated rays. If the remaining rays are mutually orthogonal, there are exactly two. Theorem~\ref{pairthm} yields (i).

Otherwise choose two distinct nonorthogonal rays. They span $\supp\rho$. Using the local isometries of Eq.~\eqref{flagpair} for this pair, every vector in the support takes the form $\eta\otimes v$. Each component $\theta$ of the optimal ensemble has nonzero overlap with at least one of the two spanning rays. By Theorem~\ref{pairthm} it has the same Schmidt rank, denoted by $\sr$, as $\eta$. Consequently
\[
 \sr(\eta)=\sr(\theta)=\sr(\eta)\sr(v_\theta).
\]
Each label $v_\theta$ in the ensemble is a product vector. Mixing the labels with their original weights proves (ii). This step concerns the ensemble components and need not hold for arbitrary superpositions in their span.

Conversely, in (i) measure the orthogonal supports and concentrate the two pure states by class. In (ii) discard the label systems and concentrate $\eta$. The corresponding pure-state ensembles give matching upper bounds on $\EF$.
\end{proof}

To see why Theorem~\ref{classification}(\ref{structextended}) needs the $p=1$ alternative, consider the rank-two state on $4\times4$
\[
 [\Phi^+]\otimes\tfrac12\big([00]+[++]\big),\qquad
 \ket{+}=(\ket0+\ket1)/\sqrt2 .
\]
The label vector $x\ket{00}+y\ket{++}$ has coefficient determinant $xy/2$. Thus the only product rays in the label span are the two indicated ones, and they overlap on both sides. Every other label ray gives a vector of full local rank after tensoring with $\Phi^+$. The support contains no product vector and no pair of rays with orthogonal supports on either side. Thus Eq.~\eqref{sectorform} is impossible, yet discarding the labels recovers one ebit.

\subsection{Proof of Proposition 1. Kernel dimension bound}\label{kernelbound}
We prove Eq.~\eqref{kernelletter} of the Letter under the Rains equalities alone. Write $D=d_A d_B$ and $\kappa=D-\rk\rho=\dim\ker\rho$. In an optimal ensemble with zero weights removed, let $m_r$ be the dimension of the span of all vectors of Schmidt rank $r$. This counts independent directions, not the number of labels.

\begin{theorem}[Kernel dimension]\label{ktheorem}
If $R_n=n\EF$ for all $n\ge1$, in particular if $\rho$ is reversible, every finite EOF-optimal ensemble satisfies
\begin{equation}\label{kb}
 \kappa\ \ge\ \sum_{r\ge2}(r^2-1)m_r .
\end{equation}
Each coefficient is sharp.
\end{theorem}
\begin{proof}
Write $\psi_i=\sum_j c_{ij}\ket{a_{ij}b_{ij}}$ in Schmidt form with $c_{ij}>0$, and set $r_i=\sr(\psi_i)$, $\Omega_i=\sum_j\ket{a_{ij}b_{ij}}$. Write $P_i,Q_i$ for the two local support projections, and $L_i=\ran P_i\otimes\ran Q_i$. Lemma~\ref{commonmatrix} below supplies a single positive operator $X$ with
\begin{equation}\label{common}
 X(P_i\otimes Q_i)=[\Omega_i]\quad\text{for all }i,\qquad
 \|X^\Gamma\|_\infty\le1 .
\end{equation}
Replacing each $\psi_i$ by $\Omega_i/\sqrt{r_i}$ preserves the complex Gram matrix. Indeed, locally orthogonal pairs remain orthogonal. For every other pair Eq.~\eqref{overlaps} gives the same inner product $ab$ before and after replacement. Matched rotations of degenerate Schmidt bases leave $\Omega_i$ unchanged, so the pairwise choices need not be made simultaneously.

Different Schmidt ranks give orthogonal subspaces by Theorem~\ref{pairthm}, and $\sum_r m_r=\rk\rho$. The replaced rank-$r$ vectors span an $m_r$-dimensional eigenspace of $X$ with eigenvalue $r$ (possibly part of a larger eigenspace). Thus
\[
 D\ge\Tr (X^\Gamma)^2=\Tr X^2\ge\sum_r r^2m_r .
\]
Subtracting $\rk\rho$ gives Eq.~\eqref{kb}. Equality forces $X^\Gamma$ to be a Hermitian unitary and $X$ to vanish on the complementary space. To attain each coefficient, populate an $r\times r$ rectangle with one Schmidt-rank-$r$ vector and every product basis direction outside it with positive weight. Testing both supports recovers the pure component with its full weight, and $\kappa=r^2-1$.
\end{proof}

\subsubsection{A common operator for all components}
We give the phase argument needed here in ensemble form. It is a specialization of the relative-entropy additivity method of Beigi \emph{et al.}~\cite[Theorem~7]{BRT}. The common action on all support rectangles is central to the dimension count.

\begin{lemma}\label{commonmatrix}
Under the hypotheses of Theorem~\ref{ktheorem}, Eq.~\eqref{common} holds for every fixed finite optimal ensemble. Moreover, writing $e^i_{jk}=\ket{a_{ij}}\otimes\overline{\ket{b_{ik}}}$ in the chosen transpose basis, one has $X^\Gamma e^i_{jk}=e^i_{kj}$.
\end{lemma}
\begin{proof}
Let $D_i=\sum_j c_{ij}^2[a_{ij}b_{ij}]$ and
$\Omega_i(t)=\sum_j c_{ij}^{\mathrm it}\ket{a_{ij}b_{ij}}$. Take arbitrary $T_i\ge0$ with $\|(\sum_i T_i)^\Gamma\|_1\le1$. For words $x$ of length $n$ use tensor products of the respective objects with product probabilities $p_x>0$. Put $D_x(s)=(1-s)D_x+sT_x/p_x$. For $0\le s\le1$ the average is feasible in Eq.~\eqref{rdef} since $\sum_x T_x=(\sum_i T_i)^{\otimes n}$. Thus
\[
 n\EF\le D\Big(\rho^{\otimes n}\Big\Vert\sum_xp_xD_x(s)\Big)
 \le\sum_xp_x D([\psi_x]\Vert D_x(s)).
\]
At zero the right side equals $n\EF$, so its right derivative is nonnegative.

For density operators $H,D'$ with $\supp H\subseteq\supp D'$ and any $T\ge0$, the derivative of $(\ln2)D(H\Vert(1-s)D'+sT)$ at $0+$ is
\[
 1-\Tr\!\left[T\int_0^\infty(D'+u\id)^{-1}H(D'+u\id)^{-1}\dd u\right].
\]
On the support this follows from the resolvent integral for the logarithm. To justify ignoring the complement, split $T$ into blocks $A,B,B^\dagger,C'$ at the support boundary. Positivity gives $B\ker C'=0$, so the Schur correction $s^2B(sC'+u\id)^{-1}B^\dagger$ is $O(s^2/(s+u))$. Both support resolvents are bounded by $1/(b+u)$ for a fixed $b>0$ and small $s$, by comparison with $(1-s)D'+u\id$. The integrated difference is therefore $O(s^2|\ln s|)$. This argument is for each fixed $n$.

For positive amplitudes $a,b$ with $y=\ln(a/b)$ the derivative kernel is
\[
 ab\frac{\ln a^2-\ln b^2}{a^2-b^2}
 =\frac{y}{\sinh y}
 =\int_{\mathbb R}e^{\mathrm ity}\frac{\pi\,\dd t}{4\cosh^2(\pi t/2)} ,
\]
with continuous value at zero. The last integral follows by $v=e^{\pi t}$ and the beta integral. Logarithmic amplitude ratios add over copies, and $p_x$ cancels the perturbation denominator. Hence
\[
 \int_{\mathbb R}\left(\sum_i\bra{\Omega_i(t)}T_i\ket{\Omega_i(t)}\right)^n
                 \frac{\pi\,\dd t}{4\cosh^2(\pi t/2)}\le1 .
\]
The continuous nonnegative base cannot exceed one anywhere, since $n$ is arbitrary. At $t=0$, semidefinite duality yields
\[
 \sup_{T_i\ge0,\ \|(\sum_iT_i)^\Gamma\|_1\le1}
       \sum_i\Tr [\Omega_i]T_i
 =\min_{X\ge[\Omega_i]\ \forall i}\|X^\Gamma\|_\infty\le1 .
\]
Indeed write $(\sum_iT_i)^\Gamma=U-V$ with $U,V\ge0$, $\Tr(U+V)\le1$. The equality multiplier gives the common majorant, and the trace multiplier bounds both signs of its partial transpose. Small positive scalar multiples of the identity give strict feasibility, and the primal is bounded.

For any unit column $z$ let $y=(\sum_j z_ja_{ij})\otimes(\sum_j\bar z_j b_{ij})$. Then $1=|\ov{y}{\Omega_i}|^2\le\bra y X\ket y\le1$, using partial conjugation for the upper bound. Thus $X-[\Omega_i]$ kills all such $y$, which span $L_i$ by polarization. This proves Eq.~\eqref{common}. The compression of $X^\Gamma$ to the partially conjugated rectangle is the swap in the indicated frames. It already preserves norms there, so the contraction has no component outside that rectangle.
\end{proof}

\subsection{Classification through kernel dimension nine}\label{ninesec}
Each independent direction of Schmidt rank two requires at least three kernel dimensions. Up to $\kappa=8$, the local support form in Theorem~\ref{classification}(\ref{structbasic}) suffices. At $\kappa=9$, three such directions can share an entangled factor, as in Theorem~\ref{classification}(\ref{structextended}).

\begin{theorem}[Small kernel]\label{nine}
Let $\kappa\le9$. The following conditions are equivalent:
\[
 \ED=\EC,\qquad \ED=\EF,\qquad \EP=\EF,\qquad
 R_n=n\EF\ \text{for every }n\ge1 .
\]
They hold exactly when at least one of the following descriptions applies. In both, $\sep$ is a separable positive operator and all pure states are normalized.
\begin{enumerate}[label=\textbf{(\Alph*)}]
\item \textbf{Successive local support tests.} There are $0\le m\le3$ entangled vectors with positive weights such that
\begin{equation}\label{typea}
 \rho=\sum_{i=1}^m p_i[\psi_i]+\sep,\qquad
 (P_i\otimes Q_i)\sep=0,\qquad
 P_iP_j=0\ \text{or}\ Q_iQ_j=0\quad(i\ne j),
\end{equation}
where $r_i=\sr(\psi_i)$ and $\sum_i(r_i^2-1)\le\kappa$. The common rate is $\sum_i p_i E(\psi_i)$.
\item \textbf{A common pure state with local labels.} Here $\kappa=9$. Each side has a four-dimensional subspace identified with a system qubit and a label qubit. Write $H$ for the product of the two subspaces and $\Pi_H$ for its projection. Grouping system qubits first, one has
\begin{equation}\label{typeb}
 \rho=p[\eta]\otimes\tau+\sep,\qquad
 (\id_{\rm sys}\otimes(\id_{\rm lab}-[t]))\Pi_H\sep=0 .
\end{equation}
Here $0<p<1$, $\eta$ is an entangled two-qubit vector and $\tau$ is a separable label state with support exactly $t^\perp$ for a product label $t$. The common rate is $pE(\eta)$. The noise may have coherences between $H$ and its complement.
\end{enumerate}
\end{theorem}
\begin{proof}
Theorem~\ref{bridge} and Eq.~\eqref{chain} give the implications from left to right. Section~\ref{classproof} derives (A) or (B) from the last condition. \proofedit{For sufficiency, we use only the recovery protocols at the end of Sec.~\ref{classproofmain}. These protocols apply directly to (A) and (B) independently of the necessity argument.} They recover the stated mean entanglement, which also upper-bounds $\EF$ by separability of the noise and, in (B), of the labels.
\end{proof}

\para{Sharpness at kernel dimension nine}
On $4\times4$ take $\eta=(3\ket{00}+4\ket{11})/5$, $\ket+=(\ket0+\ket1)/\sqrt2$ and
\begin{equation}\label{nineex}
 \tau=\tfrac13([00]+[0+]+[+0]),\qquad
 \rho=\tfrac12[\eta]\otimes\tau+\tfrac18\id_4\otimes[11] .
\end{equation}
The rank is seven, so $\kappa=9$. Equation~\eqref{typeb} gives rate $E(\eta)/2$. Every product vector in the support lies in the $11$ label block. Indeed contraction onto any other computational label would have to give both a product vector and a multiple of $\eta$, hence zero. In Eq.~\eqref{sectorform} the separable part would therefore have rank at most four. On $4\times4$ at most two entangled components can have mutually orthogonal supports on a common side. Thus rank seven forces $m=3$ with pairwise local orthogonality and a separable part spanning the whole $11$ block. Each entangled vector has Schmidt rank two, since it is locally orthogonal to another entangled vector on a four-dimensional side. The three vectors would diagonalize $[\eta]\otimes\tau$, so their label vectors would have to be product vectors. Yet in the $00,01,10$ basis
\[
 \tau=\tfrac16\begin{pmatrix}4&1&1\\1&1&0\\1&0&1\end{pmatrix}.
\]
Its largest eigenvalue $(5+\sqrt{17})/12$ is simple and its eigenvector has nonzero $01$ and $10$ coefficients. The corresponding full vector has Schmidt rank four, a contradiction. Nine is the first kernel dimension at which (B) can be necessary.

\subsubsection{Necessity of the two forms at small kernel dimension}\label{classproof}
Merge repeated rays in a finite optimal ensemble. Assume $R_n=n\EF$ for every $n$. Both Theorem~\ref{pairthm} and Lemma~\ref{commonmatrix} apply. The rectangles $L_i$ of distinct entangled rays have zero intersection. For orthogonal rays this follows from local orthogonality. For nonorthogonal rays, the two local labels in Eq.~\eqref{flagpair} are linearly independent on at least one side, so the supports on that side have zero intersection. Call a nonorthogonal pair \emph{partially overlapping on both sides} if both overlap moduli in Eq.~\eqref{overlaps} are strictly below one.

\para{No such pair}
Connect nonorthogonal entangled rays and mark each edge by the side with identical reductions. Adjacent edges cannot have different marks. Otherwise the two outer rays have nonorthogonal local supports on both sides, but different reductions on each side, contrary to the assumption and Theorem~\ref{pairthm}. Each nonsingleton connected component thus has a common reduction, say $D_A$. Equation~\eqref{overlaps} gives
\[
 \Tr_B\dy{\psi_i}{\psi_j}=\ov{\psi_j}{\psi_i}D_A
\]
within that component, also for orthogonal rays since their Bob supports are orthogonal. By sesquilinearity, diagonalizing its mixture preserves every normalized vector's reduction and the mean entanglement. The cross partial traces between different orthonormal eigenvectors vanish, so their Bob supports are orthogonal.

After each such replacement the ensemble is still optimal. Eigenvectors of different components remain mutually orthogonal, and product components are orthogonal to the entangled span. Applying Theorem~\ref{pairthm} again gives local orthogonality for all these pairs, including each signal and each product component. Equation~\eqref{kb} permits at most three entangled eigenvectors, proving (A).

\para{A pair with partial overlap on both sides}
In $H=(\ran P_1+\ran P_2)\otimes(\ran Q_1+\ran Q_2)$ write the two vectors, by Eq.~\eqref{flagpair}, as $\eta\otimes\ket{00}$ and $\eta\otimes\ket{ab}$, with $\eta$ on $M_0=\mathbb C^r\otimes\mathbb C^r$. Choosing phases, write
\[
 a=u\ket0+\sqrt{1-u^2}\ket1,\qquad b=v\ket0+\sqrt{1-v^2}\ket1,\qquad 0<u,v<1 .
\]
Choose Schmidt coordinates for $\eta$ and set
\[
 S=\sps\{\ket{00},\ket{ab}\},\quad P=\Pi_S,\quad
 \Omega=\sum_{j=1}^r\ket{jj},\quad C=\id_{M_0}-[\Omega],\quad G=\id-X .
\]
Then $G$ restricts to $C\otimes\id_S$ on $L_1+L_2=M_0\otimes S$ and kills the product-component span $N$. This span is orthogonal to every entangled rectangle by Theorem~\ref{pairthm}.

If these are the only two entangled rays, $\dim N=D-\kappa-2$. Extend $C\otimes P$ by zero outside $H$ and put $Z=G-C\otimes P$. Since $Z$ kills $N$ and $M_0\otimes S$,
\[
 \rk Z\le\kappa+2-2r^2,\qquad
 Z_{10,01}=-\frac{uv\sqrt{1-u^2}\sqrt{1-v^2}}{1-u^2v^2}\,C .
\]
The latter identity follows from $(G^\Gamma)_{11,00}=0$ by Lemma~\ref{commonmatrix} and the label matrix element of $P$. The invertible block has rank $r^2$, forcing $\kappa\ge3r^2-2\ge10$.

Any third distinct entangled ray is independent of the first two. In fact, if $w_1+w_2\in L_3$ with $w_i\in L_i$, apply on Bob's side the oblique projections onto the first two disjoint supports along each other. Each $w_i$ has Alice support in $\ran P_3$. Exchanging sides gives Bob support in $\ran Q_3$, whence $w_i\in L_i\cap L_3=0$. Equation~\eqref{kb} now forces $\kappa=9$, $m_2=3$ and no higher rank. More dependent rays are still possible.

\para{The remaining direction}
Equality in Eq.~\eqref{kb} makes $G$ zero on $N$, minus the identity on the three-dimensional replaced entangled span and the identity on its nine-dimensional complement in $N^\perp$. Thus $G^3=G$ and $\Tr G=6$. \proofedit{Equality also gives $(X^\Gamma)^2=\id$. Hence $G^\Gamma=\id-X^\Gamma=2\Pi_-$, where $\Pi_-$ projects onto the $-1$ eigenspace of $X^\Gamma$. Since $\Tr G^\Gamma=6$, we have $\rk\Pi_-=3$.} On the two system qubits $C^\Gamma=2[\chi]$, $\chi=(\ket{01}-\ket{10})/\sqrt2$. In the adapted basis the labels $00,ab$ are real. Lemma~\ref{commonmatrix} fixes the action on $M_0\otimes S$, \proofedit{accounting for two of the three dimensions of $\ran\Pi_-$. The remaining direction gives}
\begin{equation}\label{oneleft}
 G^\Gamma=2[\chi]\otimes P+2[w],\qquad \|w\|=1,\qquad w\perp M_0\otimes S .
\end{equation}
With $a^\perp=\sqrt{1-u^2}\ket0-u\ket1$ and likewise for $b^\perp$, the real basis $s=a^\perp\otimes\ket1$, $t=\ket1\otimes b^\perp$ of $S^\perp$ has overlap $uv$. Denote compression to $H$ by a subscript $H$. Both $G_H-C\otimes\id$ and its partial transpose kill $M_0\otimes S$. The first condition allows expansion in $[s],[t],\dy{s}{t},\dy{t}{s}$ with operator coefficients. Under label partial transpose the cross terms become $\dy{a^\perp b^\perp}{11}$ and its adjoint. Only the latter acts nontrivially on $00$, so its coefficient vanishes by invertibility of system partial transpose. Hermiticity removes the other term. Hence
\[
 G_H=C\otimes\id+U\otimes[s]+V\otimes[t].
\]
Write $w_H=x\otimes s+y\otimes t$. Transposing and comparing with Eq.~\eqref{oneleft} gives
\[
 2[w_H]=2[\chi]\otimes(\id-P)+U^{\Gamma_{\rm sys}}\otimes[s]+V^{\Gamma_{\rm sys}}\otimes[t].
\]
The coefficients of $\id-P$ in this expansion are entries of the inverse Gram matrix. Thus $xy^\dagger=-uv[\chi]/(1-u^2v^2)$. Both vectors are nonzero multiples of $\chi$. Write $w_H=\chi\otimes z$. The diagonal terms then show that
\[
 G_H=C\otimes M,\qquad M=P+[z],\qquad
 \id-M=\alpha[s]+\beta[t]\quad(\alpha,\beta\in\mathbb R).
\]
Here $z\in S^\perp$ has nonzero coefficients along both basis vectors. We must exclude coupling to $H^\perp$ before using $G^3=G$.

\para{Exterior blocks}
Split $w$ into $w_H,w_A,w_B,w_{AB}$ according to which local spaces lie outside the chosen four dimensions. The contractions of $z$ on Alice's label with $0$ and $a$ are both nonzero. Otherwise $z$ would be proportional to $t$ or $s$, respectively, by orthogonality to $S$. The same holds on Bob's side with $0,b$.

Let $\mu$ be an exterior Alice index, $i,j,k$ system indices and $\gamma,\nu,\delta$ label indices. Undoing the partial transpose in Eq.~\eqref{oneleft} gives
\[
 \bra{\mu,j\nu}G\ket{i\gamma,k\delta}
 =2(w_A)_{\mu,k\delta}\overline{\chi_{ij}z_{\gamma\nu}} .
\]
For $(c,d)=(0,0),(a,b)$, with $0$ denoting the basis vector, sum against $c_\gamma d_\delta$. Invariance of $M_0\otimes S$ gives
\[
 0=2\bar\chi_{ij}
 \left(\sum_\delta(w_A)_{\mu,k\delta}d_\delta\right)
 \left(\sum_\gamma\bar z_{\gamma\nu}c_\gamma\right).
\]
Choose $i,j,\nu$ with the outer factors nonzero. Independence of $0,b$ forces $w_A=0$. Similarly, for an exterior Bob index $\mu'$,
\[
 \bra{i\gamma,\mu'}G\ket{j\nu,k\delta}
 =2\chi_{ik}z_{\gamma\delta}\overline{(w_B)_{j\nu,\mu'}} ,
\]
and the same inputs give $w_B=0$. The block from $H$ to the doubly exterior space involves $w_Aw_B^\dagger$ before transposition, so it vanishes as well. Thus $H$ is invariant under $G$.

Now $G_H^3=G_H$ and $C^2=\id$ imply $M^3=M$. The eigenvalue $\|z\|^2>0$ is one, so $w_{AB}=0$. As $\id-M$ is a rank-one projection and $s,t$ are independent, exactly one of $\alpha,\beta$ is one and the other zero. Relabeling if needed gives $G=C\otimes(\id-[t])$ on $H$ and zero elsewhere.

\para{All components}
On every entangled rectangle $L_i$ the restriction of $G$ is invertible, so $L_i\subseteq\ran G$. Its flattened vector belongs to the $-1$ eigenspace $\sps\{\Omega\}\otimes t^\perp$. Thus $\Omega_i/\sqrt2=(\Omega/\sqrt2)\otimes l_i$ with a product label $l_i$, since its Schmidt rank is two. This fixes both local supports and implies $\psi_i=\eta_i\otimes l_i$. The only product rays in $S^\perp$ are $s,t$ (take the determinant of a linear combination), and they are not orthogonal. Hence $l_i\perp t$ overlaps $00$ or $ab$. Projecting onto the corresponding rectangle in Eq.~\eqref{filter} makes $\eta_i$ proportional to $\eta$. Since $m_2=3$, the labels span $t^\perp$. The product components belong to $\ker G$ and span $D-12>0$ dimensions. \proofedit{Since $C$ is invertible, $\Pi_H\ker G=M_0\otimes\sps\{t\}$. Thus the compression of $\sep$ to $H$ is supported on label $t$, and the nonzero product contribution ensures $p<1$.} This proves Eq.~\eqref{typeb} and completes the necessity argument.

\subsection{A \revised{three-copy} test through kernel dimension five}\label{coranksec}
For the smaller range the all-powers hypothesis can be replaced by one equality at \revised{three copies}.

\begin{theorem}[Near full rank]\label{corank}
Let $\kappa=d_A d_B-\rk\rho\le5$. The conditions $\ED=\EC$, $\ED=\EF$, $\EP=\EF$ and \revised{$R_3=3\EF$} are equivalent. They hold exactly when $\rho$ is separable or
\begin{equation}\label{oneblock}
 \rho=p[\psi]+\sep,\quad 0<p\le1,\quad
 \sr(\psi)=2,\quad (P_\psi\otimes Q_\psi)\sep=0
\end{equation}
for a normalized $\psi$ and a separable positive operator $\sep$. In the latter case $\ED=\EP=\EC=\EF=pE(\psi)$. In particular, every entangled state with $\kappa\le2$ satisfies \revised{$\ED\le\EP\le R_3/3<\EF$}. In this case $\ED<\EC$.
\end{theorem}

\begin{proof}
\revised{Assume $R_3=3\EF$. By Sec.~\ref{tripletest}, Eq.~\eqref{filter} holds, so $K_i=L_i\cap\psi_i^\perp$ lies in $\ker\rho$ for each entangled component.} Thus $r_i^2-1\le\kappa$, excluding all such components for $\kappa\le2$ and leaving only rank two for $\kappa\le5$. \revised{For two distinct entangled rays, $L_i\cap L_j=0$. For a nonorthogonal pair at least one overlap in Eq.~\eqref{overlaps} has modulus below one, so the corresponding local supports have zero intersection. For an orthogonal pair either one side is locally orthogonal or the rank-two argument of Sec.~\ref{tripletest} gives zero intersection on Alice's side.} Two such rays would therefore require $\dim(K_i+K_j)\ge6$. All remaining product components are orthogonal to the sole entangled rectangle by Eq.~\eqref{filter}. Conversely the two local tests isolate $\psi$ with probability $p$. Theorem~\ref{bridge} and Eq.~\eqref{chain} give the equivalences.
\end{proof}

\para{Sharp thresholds}
For $N=d_A d_B>4$ with both local dimensions at least two, choose a Schmidt-rank-two vector $\psi$ and put $\Pi=P_\psi\otimes Q_\psi$. The state
\[
 \rho=p[\psi]+(1-p)\frac{\id-\Pi}{N-4},\qquad 0<p<1 ,
\]
has kernel dimension three. The remainder is separable since $\id-\Pi=(\id-P_\psi)\otimes\id+P_\psi\otimes(\id-Q_\psi)$. Thus equality with positive yield is possible already at $\kappa=3$.

At $\kappa=6$, a single entangled ray need no longer suffice. On $4\times4$ let $P_0,P_1$ project onto the local levels $\{0,1\}$ and $\{2,3\}$, respectively, and let $\eta_j$ be the standard Bell state in the corresponding diagonal block. Set
\begin{equation}\label{six}
 \rho=\tfrac14\big([\eta_0]+[\eta_1]\big)
      +\tfrac1{16}\big(P_0\otimes P_1+P_1\otimes P_0\big).
\end{equation}
The rank is $2+8=10$. Both parties measure the two sectors and retain matching outcomes, giving $\ED=\EF=1/2$. Every product vector in the support projects to zero in both diagonal blocks, since each block contains only one entangled ray and local projection preserves product form. The compression to the direct sum of the two diagonal blocks has rank two. One pure component and a separable remainder could give rank at most one there. This proves sharpness of the cutoff five for the single-ray conclusion.

\begin{corollary}[Instability under white noise]\label{noise}
For any entangled $\rho$, put $\rho_\epsilon=(1-\epsilon)\rho+\epsilon\id_D/D$, $0<\epsilon\le1$. Whenever $\rho_\epsilon$ remains entangled, it satisfies $\ED(\rho_\epsilon)<\EC(\rho_\epsilon)$. This holds for all sufficiently small positive $\epsilon$.
\end{corollary}
\begin{proof}
The state has full rank, so Theorems~\ref{corank} and~\ref{bridge} apply. The separable states form a closed set.
\end{proof}
Thus even the perfectly flagged state in Eq.~\eqref{erase} loses reversibility under arbitrarily weak white noise. The same argument applies to mixing with any full-rank state.

\begingroup\revisioncolor
\subsection{Why two or three copies can miss the loss}\label{hierarchy}

Wang and Duan~\cite{WD} showed that the Rains bound per copy can drop at two copies. We prove sharpness for rows two and three of Table~\ref{overview} by delaying the first drop below EOF.

\para{Two rank-two examples}
For $d=3,4$ choose real local unit vectors $a_i,b_i$ ($0\le i<d$). The only nonzero off-diagonal entries of their respective Gram matrices, up to symmetry, are
\[
 \ov{a_0}{a_2}=\ov{b_1}{b_{d-1}}=\mu,\qquad \mu=10^{-7}.
\]
Both matrices are positive definite. The $g_i=\ket{a_i b_i}$ are orthonormal. Take
\[
 \psi=\frac{4g_0+g_1}{\sqrt{17}},\qquad
 \phi=\begin{cases}
 g_2 & (d=3),\\
 (5g_2+g_3)/\sqrt{26} & (d=4),
 \end{cases}
 \qquad\rho=p[\psi]+(1-p)[\phi],\quad 0<p<1 .
\]
Writing $\eav=pE(\psi)+(1-p)E(\phi)$, we claim
\[
 R_j/j=\EF=\eav\quad(1\le j<d),\qquad R_d/d<\EF .
\]
It suffices to prove $R_n=n\eav$ at $n=d-1$. Subadditivity and Eq.~\eqref{chain} give all earlier equalities and optimality of this ensemble. Its vectors are orthogonal but locally nonorthogonal on both sides. Thus equality at $d$ contradicts Sec.~\ref{tripletest} for $d=3$ or Theorem~\ref{pairthm} for $d=4$. Local isometries preserve $R_j$ by data processing in both directions using local left inverses. Hence three copies are necessary uniformly on $3\times d_B$ for $d_B\ge3$, and four for rank two when both local dimensions are at least four.

\para{A certificate at length $n=d-1$}
Let $i,j,u,v$ now be strings of length $n$. For local tensor products $a_i,b_j$ put $e_{ij}=\ket{a_i b_j}$ and $g_i=e_{ii}$. The Gram matrix of the $e_{ij}$ is $J=A\otimes B$ for the local Gram matrices $A,B$. Replacing $0,1$ by $\psi$ and the other symbols by $\phi$ gives the component word. Write $i\sim j$ for equal words and $i\equiv j$ if also $t_i=t_j$ for their Schmidt amplitudes. Within a word this means equal counts of $1$ and, for $d=4$, of $3$, by multiplicative independence of $4,5$.

Put $F_{ij}=f(\ln(t_i/t_j))$ for $i\sim j$ and zero otherwise, using $f$ from Sec.~\ref{tripletest}. Then $F_{ij}=1$ for $i\equiv j$ and $0\le F_{ij}\le150/151$ otherwise. Indeed $|u\ln4+v\ln5|\ge\ln(5/4)>1/5$ for integers $0<|u|+|v|\le3$, and $\sinh y\ge y+y^3/6$ for $y\ge0$.

Orthogonality of the $g_i$ across words gives $D(\rho^{\otimes n}\Vert\sigma)=n\eav$ in Eq.~\eqref{joint}. The gradient of $\Tr\rho^{\otimes n}\ln\sigma$ on $\supp\sigma$, extended by zero, is
\[
 L=\sum_{ij}F_{ij}\dy{g_i}{g_j}.
\]
Word probabilities cancel within each block. By Eqs.~\eqref{tangent} and~\eqref{dual} we need $X\ge L$ with $\|X^\Gamma\|_\infty\le1$.

\para{Prescribed entries}
Specify the real symmetric matrix of inner products $Y_{uv,ij}=\bra{e_{uv}}X\ket{e_{ij}}$. For $i\equiv j$ and arbitrary $u,v$, impose the constraints
\[
 Y_{uv,ij}=\mathbf1_{\{i=j\}}\sum_{k\sim i} A_{uk}B_{vk}F_{ki},
 \qquad Y_{uj,iv}=A_{uj}B_{vi}.
\]
Include the transposed entries. The rules fix these columns to those of $L$ and enforce $X^\Gamma e_{ij}=e_{ji}$, respectively. Fill unspecified entries with $\delta=1/500$ on the diagonal and zero elsewhere.

To check consistency, observe that for given $u,v$ there is at most one $k$ with $A_{uk}B_{vk}\ne0$, by intersecting the two sets of allowed letters at each site. For $i\equiv j$ with $i\ne j$, no such $k$ exists for $u=i,v=j$. Every differing site would have to change $0$ to $1$ in going from $i$ to $j$, contradicting the equal counts. For $i=j$ only $k=i$ contributes. This verifies the first rule and its transpose. Where the second rule meets a prescribed column, $i\equiv v$. If $v\ne i$ both values vanish. If $v=i$, then $B_{jk}=\mathbf1_{\{j=k\}}$ for $k\sim i$ and $F_{ji}=1$, giving $A_{uj}$ as required. The row check is symmetric.

It remains to show $A_{uj}B_{vi}=A_{iv}B_{ju}$ when $i\equiv j$ and $u\equiv v$. Within the same component word the local Gram matrices are identities. For different words, suppose the left side is nonzero. At each site with the same component, $u=j$ and $v=i$ locally. At the other sites the only possibilities for $(i,j\mid u,v)$ are
\[
 \begin{array}{c|cc}
 d=3 &(1,0\mid 2,2)&(2,2\mid 0,1)\\
 d=4 &(1,0\mid 2,3)&(3,2\mid 0,1).
 \end{array}
\]
Adding the two differences of the counts of $1$ shows that the two types occur equally often. Each occurs at least once. Balancing the count of $1$ in $i,j$ requires a further common $\psi$ site, and for $d=4$ balancing the count of $3$ also requires a common $\phi$ site. This would require at least $d$ sites. Interchanging the two pairs excludes a nonzero right side as well.

\para{Positivity and contraction}
Write $Y^\natural_{uv,ij}=Y_{uj,iv}$ for the matrix elements of $X^\Gamma$ in this real basis. At $\mu=0$, $Y_0$ equals $F$ on the coordinates $ii$. The second rule adds nothing since its only nonzero prescriptions have $u=j,v=i$. Elsewhere $Y_0$ is diagonal with entry zero for $i\equiv j$ and $\delta$ otherwise. Each entry changes by at most $\mu$ by uniqueness of $k$. Thus for $N=d^{2n}\le4096$,
\[
 \max\{\|Y-Y_0\|_\infty,\|Y^\natural-Y_0^\natural\|_\infty\}\le N\mu,\qquad
 \|J-\id\|_\infty\le(1+\mu)^{2n}-1\le7\mu .
\]
The inner-product matrix for $X-L$ vanishes in all rows and columns $ij$ with $i\equiv j$. On the complementary block each entry for $L$ has modulus at most $\mu^2$, since each unmatched basis vector overlaps at most one $g_k$, by at most $\mu$. Hence the block is bounded below by $(\delta-N\mu-N\mu^2)\id>0$.

Let $h_{ij}$ denote the coordinate unit vectors. The second rule gives $Y^\natural h_{ij}=Jh_{ji}$ for $i\equiv j$. Thus $J-Y^\natural$ annihilates all the corresponding symmetric combinations, including $h_{ii}$, and $J+Y^\natural$ annihilates the antisymmetric ones. At zero overlap these are their full kernels. Indeed, on every remaining pair $ij,ji$ with $i\not\equiv j$, $Y_0^\natural$ has diagonal $\delta$ and off-diagonal $F_{ij}$, giving gaps of at least $1-\delta-150/151>\delta$ for both signs. The nonzero eigenvalues on the equal-amplitude pairs are $2$ for the corresponding sign test. The kernels are preserved exactly and the perturbation norm is at most $(N+7)\mu<\delta$. Consequently $J\pm Y^\natural\ge0$. Invertible congruence gives $X\ge L$ and $-\id\le X^\Gamma\le\id$, completing the certificate.
\par\endgroup

\section{Proof of Theorem 4. \genericedit{Generic and exponential irreversibility}}\label{exp}

\genericedit{Section~\ref{genericsupport} proves the measure-zero claim. We derive a common sufficient condition for exponential irreversibility~\cite{Kondra} and apply it to generic supports and the families in Table~\ref{overview}.} For any positive integer $k$, define
\begin{equation}\label{cert}
 r_k=R_k/k,\qquad U_k=\min\{\Esq,r_k\}.
\end{equation}
By Eq.~\eqref{chain} and the PPT converse of Lami~\cite[Theorem~2]{Lami}, $\ED\le\EP\le U_k\le\EC$. Thus $\EP=\EC$ is also equivalent to $\EP=\EF$ by Theorem~\ref{bridge}. The cost here and below always refers to LOCC preparation.

\begin{corollary}[From a finite-copy deficit to a rate loss]\label{deficit}
If $U_k<\EF$, then $U_k<\EC$.
\end{corollary}
\begin{proof}
If $U_k=\EC$, then $U_k\le\Esq\le\EC$ forces $\Esq=\EC$. Theorem~\ref{bridge} gives $\EF=\EC=U_k$, a contradiction.
\end{proof}
In particular, $r_k<\EF$ guarantees $U_k<\EC$, although it does not by itself justify using $r_k$ as an upper bound strictly below the cost.

Let $F(\rho,\sigma)=\|\sqrt\rho\sqrt\sigma\|_1^2$ denote squared fidelity. For a fixed rate $R>0$ and $n$ copies of $\rho$, set $K_n=\lfloor 2^{nR}\rfloor$ and let $\Phi_{K_n}$ denote the projector onto a maximally entangled state of Schmidt rank $K_n$. Define
\begin{align}
 \ft^{\mathrm{PPT}}(n,R)&=\sup_{\Lambda\ \mathrm{PPT}}\Tr\!\left[\Phi_{K_n}\Lambda(\rho^{\otimes n})\right],
 \label{dist}\\
 \fp(n,R)&=\sup_{\Lambda\ \mathrm{LOCC}} F\!\left(\rho^{\otimes n},\Lambda(\Phi_{K_n})\right).
 \label{prep}
\end{align}
Restricting Eq.~\eqref{dist} to LOCC gives $\ft(n,R)$ in Eq.~\eqref{expfidelity}. The two tasks are separate experiments with the same entanglement budget $\log_2 K_n$.

\begin{theorem}[Exponential fidelity bounds in arbitrary finite dimensions]\label{strong}
Suppose $U_k<\EF(\rho)$ for some finite $k$. For every rate
\begin{equation}\label{interval}
 U_k<R<\EC(\rho),
\end{equation}
\genericedit{there exists a constant $\xi(R)>0$ such that for all sufficiently large $n$,}
\begin{equation}\label{twoway}
 \genericedit{\max\{\ft^{\mathrm{PPT}}(n,R),\fp(n,R)\}\le 2^{-n\xi(R)}.}
\end{equation}
\end{theorem}
\begin{proof}
Corollary~\ref{deficit} makes the interval nonempty.

\para{Distillation}
If $R>\Esq$, Theorem~2 of Ref.~\cite{Lami} gives a positive exponent. To accommodate integer rounding, use any strictly intermediate rate between $\Esq$ and $R$. A maximally entangled target of larger rank converts deterministically by LOCC to one of smaller rank, and fidelity cannot decrease under the same conversion of the output.

Otherwise $R>r_k$. Choose a positive definite feasible $X$ for $k$ copies such that $D(\rho^{\otimes k}\Vert X)<kR$. This is possible by mixing a minimizer with a sufficiently small amount of the maximally mixed state. For $\alpha>1$ the sandwiched R\'enyi divergence is
\[
 \widetilde D_\alpha(\omega\Vert X)
 =\frac{1}{\alpha-1}\log_2\Tr
  \left(X^{(1-\alpha)/(2\alpha)}\omega X^{(1-\alpha)/(2\alpha)}\right)^\alpha .
\]
Its limit as $\alpha\downarrow1$ is $D(\omega\Vert X)$, so fix $\alpha>1$ such that $D_*=\widetilde D_\alpha(\rho^{\otimes k}\Vert X)<kR$. Write $n=kh+b$ with $0\le b<k$. Use the feasible comparison operator $X^{\otimes h}\otimes\pi^{\otimes b}$, where $\pi=\id_D/D$. Data processing~\cite{Beigi,EW} under the protocol and the binary test of Sec.~\ref{basic} gives
\begin{equation}\label{distbound}
 \log_2\ft^{\mathrm{PPT}}(n,R)\le
 -\frac{\alpha-1}{\alpha}\left(\log_2 K_n-hD_*-b\widetilde D_\alpha(\rho\Vert\pi)\right).
\end{equation}
Indeed the comparison operator passes the test with weight at most $1/K_n$. Keeping only the pass term in the classical R\'enyi divergence gives Eq.~\eqref{distbound}. Subnormalized comparison operators are covered by scaling out their trace on both sides of data processing. The expression in parentheses is $n(R-D_*/k)+O(1)$.

\para{Preparation}
Choose $R<R'<\EC$. For large $n$, $\lfloor nR'\rfloor$ Bell pairs suffice to produce $\Phi_{K_n}$ exactly. By Theorem~3.1 of Ref.~\cite{Schmitt}, a binary test has target rejection probability $\alpha_n$ and acceptance probability $\beta_n$ on any such LOCC preparation, with $\alpha_n+\beta_n\le e^{-\lambda n}$ for some $\lambda>0$. Monotonicity of fidelity under this test gives
\[
 \sqrt{\fp(n,R)}\le\sqrt{2e^{-\lambda n}},
\]
since for each output the root fidelity is at most $\sqrt{\alpha_n}+\sqrt{\beta_n}$. Taking a common smaller exponent proves Eq.~\eqref{twoway}.
\end{proof}

\begin{proof}[Proof of Theorem~\ref{expcriterion}]
\genericedit{Fix $2\le m\le d_A d_B$. By Sec.~\ref{genericsupport}, for Haar-almost every $m$-plane $S$, each entangled $\rho$ with $\supp\rho=S$ satisfies $r_3<\EF$. Thus $U_3<\EF$ and Corollary~\ref{deficit} gives $\ED\le U_3<\EC$. Since $\ft\le\ft^{\mathrm{PPT}}$, Theorem~\ref{strong} gives the bound in Eq.~\eqref{expfidelity} for each $R\in I=(U_3,\EC)$. This interval may depend on $\rho$.}

\genericedit{For an irreversible state in Table~\ref{overview}, Theorem~\ref{classification} and Eq.~\eqref{chain} give $r_k<\EF$ at the indicated $k$ in the first four rows. In the last row, equality for all $k$ would imply reversibility by Theorem~\ref{nine}. Some finite $k$ thus suffices, with no uniform cutoff implied. The same argument gives Eq.~\eqref{expfidelity} for each $R\in (U_k,\EC)$, proving the forward implication of Theorem~\ref{expcriterion}.}

\genericedit{Conversely, suppose there is a nonempty open interval $I\subset(0,\infty)$ such that for each $R\in I$, Eq.~\eqref{expfidelity} holds for some $\xi(R)>0$ and all sufficiently large $n$.} For $0<R<\ED$, choose an achievable distillation rate strictly above $R$. For all large $n$, the ideal output then converts exactly to $\Phi_{K_n}$ by LOCC, so monotonicity of fidelity gives distillation fidelity tending to one. For $R>\EC$, choose an achievable preparation rate strictly below $R$. For all large $n$, $\Phi_{K_n}$ supplies the required Bell pairs by deterministic LOCC, so the preparation fidelity tends to one. Hence $I\subseteq[\ED,\EC]$. Since $I$ is open and nonempty, $\ED<\EC$. This implication holds in arbitrary finite dimensions.
\end{proof}

Theorem~\ref{strong} makes no assertion at the endpoints of Eq.~\eqref{interval}. For a qubit, Eq.~\eqref{strict} gives the explicit nonempty subinterval $R_2/2<R<\EF$. In all five rows, PPT distillation at the single-copy EOF rate itself has exponentially small fidelity for an irreversible state, by the distillation argument alone. \revised{The same conclusion holds for the generic entangled states of Sec.~\ref{genericsupport}, since $R_3/3<\EF$ there.}

\end{document}